\documentclass[11pt]{article}

\usepackage[margin=1in]{geometry}
\usepackage[T1]{fontenc}
\usepackage[utf8]{inputenc}
\usepackage{lmodern}
\usepackage{amsmath}
\usepackage{booktabs}
\usepackage{graphicx}
\usepackage{xcolor}
\usepackage{soul}
\usepackage[numbers,sort&compress,super]{natbib}
\usepackage{xr-hyper}
\PassOptionsToPackage{hyphens}{url}
\usepackage[colorlinks=true,linkcolor=blue!50!black,citecolor=blue!50!black,urlcolor=blue!50!black]{hyperref}
\usepackage{setspace}
\sethlcolor{yellow}

\title{Large language models predict which studies replicate by pattern recognition}
\author{Bradley C. Love\\[2pt]\small EmpiriQal, Inc., Santa Fe, NM, USA\\\small \href{mailto:love@empiriqal.ai}{love@empiriqal.ai}}
\date{}

\makeatletter\g@addto@macro{\UrlBreaks}{\do\_}\makeatother

\begin{document}

\maketitle

\begin{abstract}
Replication studies take years and cost millions, so most published findings are never tested again. I asked whether large language models (LLMs) can make this judgement by pattern recognition alone, without reasoning. Using materials from the SCORE replication project, an LLM predicted the likelihood of replication from a paper's abstract, the claim tested, and the original finding. LLMs were not trained for this task. Nevertheless, on 57 high-powered replications, this readout ranked outcomes with an area under the curve (AUC) of 0.838 (95\% CI 0.723 to 0.932), significantly better than a typical individual expert and at least matching expert crowds. Eliciting judgement by token probability was superior to stated response, consistent with pattern recognition. LLMs' replication forecasts were affected by both the original finding (e.g., its $p$-value) and the content of the study. Asking models to reason (rather than pattern recognize) made predictions numerically worse, at far greater computational cost.
\end{abstract}

Replication is the most direct test of a scientific finding, and it is slow and expensive. Concerns that many published findings are false\citep{ioannidis2005} have been borne out by large replication projects, which have shown that a substantial share of published findings in the social and behavioural sciences do not hold up when tested again\citep{osc2015,camerer2016,camerer2018}. The most ambitious of these, the SCORE program of the US Defense Advanced Research Projects Agency (DARPA), began in early 2019\citep{cos2019}. It involved 865 researchers who analysed nearly 3,900 articles\citep{ki2026}, and its main replication results were published seven years later\citep{tyner2026}. From USAspending.gov, I estimate its total cost, excluding DARPA's own program management and evaluation, at about \$26.6 million. For all this effort, SCORE replicated 274 claims from 164 papers, finding a statistically significant result in the original direction for 55\% of them\citep{tyner2026}. These were behavioural studies, which are relatively cheap to replicate; replications that require brain imaging, costly apparatus and materials, or special populations cost far more. At this pace and cost, almost all published findings will never be tested directly, and for most of them any assessment of replicability will have to be made in silico. A cheap and reliable way to judge which findings are likely to replicate would help researchers decide what to build on, funders and journals decide what to scrutinize, and replication teams decide where their effort is best spent.

People are effective at making replication judgements. Prediction markets and surveys of researchers have forecast replication outcomes above chance in several projects\citep{dreber2015,camerer2018,forsell2019,gordon2021}, structured group elicitation does likewise\citep{fraser2023,wintle2023,marcoci2025}, and even laypeople reading short descriptions of studies do better than chance\citep{hoogeveen2020}. Alongside its replications, SCORE funded two large human forecasting efforts, the repliCATS structured elicitation, with 497 participants, and the Replication Markets prediction markets, with 331 active participants\citep{mody2026,wilkinson2026}. These crowds are the strongest available benchmark, but forecasting at this scale is itself a major undertaking. Statistical and text-based machine learning models trained on earlier replications have approached the accuracy of prediction markets\citep{altmejd2019,yang2020,youyou2023}. SCORE itself funded three teams to build AI systems that assessed claims from the full text of papers, using engineered features, knowledge graphs, argument structures and synthetic prediction markets; by the teams' own account, these systems ``failed to discriminate between replicable and non-replicable claims''\citep{rajtmajer2026}, though to be fair their focus was on mirroring human judgements in an explainable fashion.

Large language models (LLMs) trained on the scientific literature may offer a different route. The machine learning classifiers mentioned above were trained on the text of fewer than 500 replicated papers\citep{yang2020,youyou2023}, and critics have argued that they are likely to learn superficial features of a paper's text rather than the underlying science\citep{crockett2023}. The LLMs I use were never trained on replication outcomes, or on replication at all; they serve as general pattern recognizers, drawing only on the structure of the scientific literature as reflected in the models. In previous work in neuroscience, LLMs outperformed human experts at predicting which of two versions of a study's results was the real one, by integrating noisy patterns across the literature\citep{luo2025}. There, base models, trained only to predict text, outperformed models further trained to chat, as expected if the task is one of pattern recognition. LLM systems also approach human crowds in forecasting world events\citep{halawi2024,schoenegger2024}. The approach here is universal: a fixed template presents the study and asks a question, and the answer is read from the model's probabilities, with nothing trained or engineered for the task. If it succeeds, it does so by recognizing patterns in the literature, not by deeply reasoning about the studies or understanding them.

If predicting replication is a matter of pattern recognition, the judgement is best read from the probability the model assigns to an answer word\citep{kadavath2022,holtzman2021}, and processing beyond that should not help, whether training to chat, stating a probability in words\citep{tian2023,xiong2024} or reasoning before answering. Reasoning\citep{wei2022}, trained by reinforcement learning on problems with checkable answers\citep{guo2025}, has transformed performance in mathematics, where an AI system recently disproved a long-standing conjecture in discrete geometry\citep{openai2026}, but it helps much less elsewhere and sometimes not at all\citep{sprague2025,liu2025}. A problem in mathematics can be worked through step by step, whereas outcomes in the social and biological sciences depend on thousands of interacting variables, so a judgement rests on an overall impression rather than a chain of logic. A further concern that I will address, specific to any evaluation on published outcomes, is that a model may have seen the results during training\citep{golchin2024}, so that what looks like a judgement is in fact recall.

Here I asked open-weight LLMs, served locally so that their token probabilities could be read directly, to predict whether each SCORE replication succeeded, given only the original paper's abstract, the claim tested, and the original finding. I compared the models with individual forecasters from both SCORE forecasting teams and with the teams' aggregate forecasts, focusing, as the forecasting teams did\citep{mody2026}, on replications with high statistical power. I tested whether the models had memorized the outcomes and, as a final precaution, replicated the basic findings with an older model released before the main SCORE publication. I find that the probability of answering ``yes'' rather than ``no'', read from a single forward pass, ranks replications significantly better than a typical individual expert, better than most individual forecasters and at least as well as the expert crowds; that the model ranks replications well from the claim alone, which suggests a general sense of which findings are likely to be true, and that the original finding and abstract together can help further; that the predictions do not depend on the models having seen the outcomes; that ranking improves with model size; and that reasoning makes the best predictions numerically worse. Without reasoning, the graded probability of ``yes'' against ``no'' ranks the replications well; after reasoning, the model answers ``yes'' or ``no'' with near certainty. In some ways, the LLMs' operation parallels how people's judgements change when they think aloud to explain their choices\citep{ericsson1980}, which can lead to worse choices\citep{wilson1991}.

\section*{Results}

\subsection*{Task and readouts}
For each of the 274 claims that a SCORE replication team tested\citep{tyner2026}, a model was shown the original paper's abstract, the claim tested and the original finding, usually with its test statistic and $p$-value, and asked whether the replication found a statistically significant result in the same direction as the original (Fig.~\ref{fig:setup}; prompts in Supplementary Section~\ref{S-sec:prompts}). The same fixed template was used for every claim. Following SCORE, a replication succeeded if it found such a result; 151 of the 274 did. The model answered ``yes'' or ``no'' and gave a probability from 0 to 100 that the replication succeeded. I read two scores from each response: the \emph{token score}, the probability the model assigned to ``yes'' relative to ``no'' when giving its answer,
\begin{equation}
s_{\text{token}} = \frac{p(\text{yes})}{p(\text{yes}) + p(\text{no})},
\end{equation}
and the \emph{stated score}, the probability the model wrote, divided by 100. The token score is available after a single forward pass over the prompt; the stated score is produced afterwards.

\begin{figure}[t]
\centering
\includegraphics[width=\textwidth]{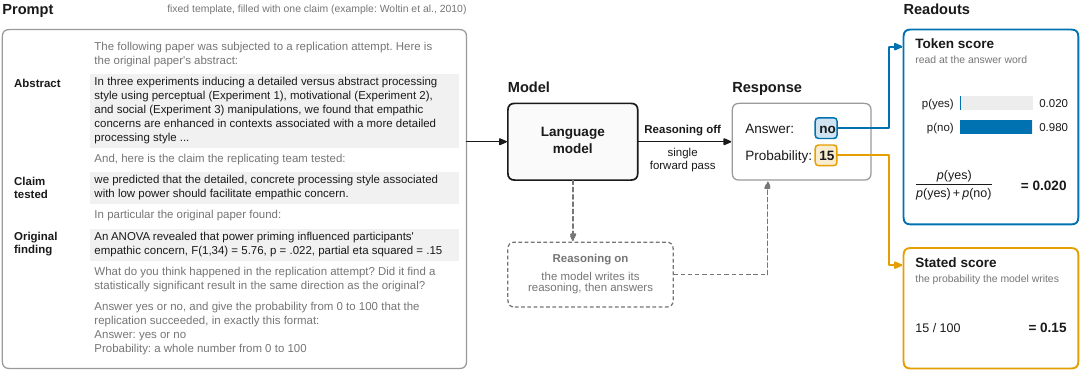}
\caption{\textbf{Obtaining judgements from language models.} Each model receives, in a fixed template, the original paper's abstract, the claim the replication team tested and the original finding, and is asked whether the replication found a statistically significant result in the same direction. Two readouts are taken: the token score, the probability of ``yes'' relative to ``no'' when the model gives its answer, available from a single forward pass; and the stated score, the probability from 0 to 100 that the model writes. With reasoning on, the model writes its reasoning before answering, and both readouts are taken after it. In the ablations, the original finding, the abstract or both are removed from the template. In the figure, the prompt shown is that of one replication claim, with the abstract shortened for illustration, and the response and readouts are Qwen3.8's without reasoning.}
\label{fig:setup}
\end{figure}

Human forecasts (the human set) are available for 135 of the 274 replicated claims. Of these, a subset of 57 (the high-power set) were replicated with high statistical power: at least 80\% power to detect half the original effect, the definition used by the forecasting teams, comprising 37 new data and 20 secondary data replications\citep{mody2026}. I treat the high-power set as the primary test, because it matches the question the forecasters answered, about a high-powered replication, and because low-powered replications add noise to the outcome itself. I measure prediction by the area under the receiver operating characteristic curve (AUC), the probability that a randomly chosen success is ranked above a randomly chosen failure\citep{hanley1982}; it does not depend on a decision threshold. I focus on Qwen3.8 27B\citep{qwen38}, an instruction-tuned model, which I chose at the outset for three reasons: it was the most recent and one of the strongest open-weight models on standard benchmarks; its weights are open, which the token score requires, because it is read directly from the model's probabilities; and its reasoning can be switched on or off, so the same model can be compared with and without reasoning. As the focus is on pattern recognition, unless stated otherwise, reported results do not involve reasoning.

\subsection*{A single forward pass outperforms individual expert forecasters}

\begin{figure}[t]
\centering
\includegraphics[width=\textwidth]{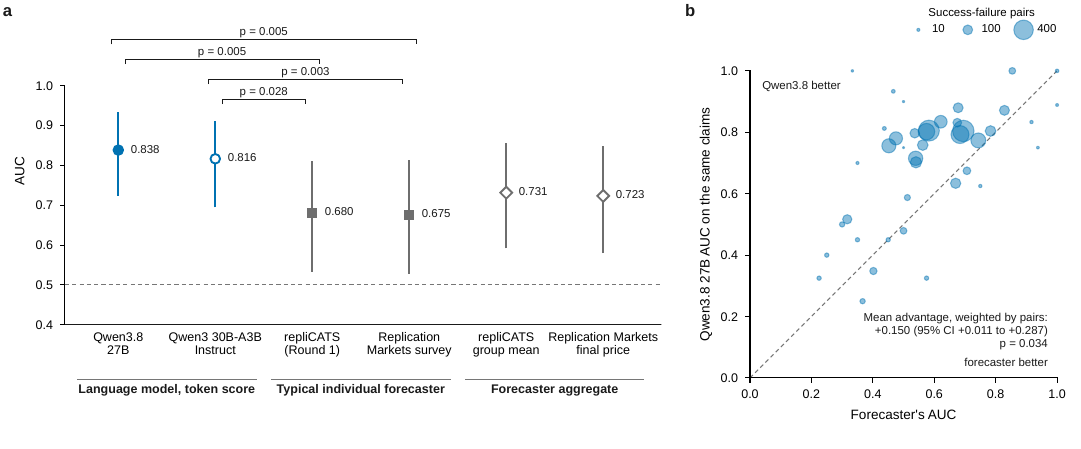}
\caption{\textbf{A single forward pass surpasses human forecasters.} \textbf{a}, Ranking accuracy (AUC) on the 57 high-power claims, with 95\% bootstrap intervals, for the token scores of Qwen3.8 (filled circle) and of Qwen3 30B-A3B Instruct, a model released before the outcomes were public, for a typical individual forecaster from each team (squares) and for the two teams' aggregates (diamonds). The dashed line marks chance. Brackets give two-sided $p$-values for each model against each typical individual, with the individual averaged over raters within each of 10,000 bootstrap resamples of claims; the comparisons with the Replication Markets survey use the 55 claims with survey estimates. \textbf{b}, Qwen3.8 against each of the 41 Replication Markets survey forecasters who rated at least five high-power claims, including a success and a failure: the forecaster's AUC and Qwen3.8's AUC on exactly the claims that forecaster rated. Points above the diagonal are forecasters the model outperformed (73\%). Marker area is proportional to the forecaster's number of success-failure pairs (successes rated times failures rated), and the label gives the mean advantage with forecasters weighted by these pairs.}
\label{fig:humans}
\end{figure}

Qwen3.8's token score ranked the high-power replications with an AUC of 0.838 (95\% CI 0.723 to 0.932; Fig.~\ref{fig:humans}a). A model is a single forecaster, so the natural comparison is with a single human. I compared it with a typical individual, one participant drawn at random for each claim from those who rated it, averaged over many such draws, using each repliCATS participant's own estimate made before group discussion and each Replication Markets participant's survey estimate (Methods). A typical individual ranked the high-power replications with an AUC of 0.680 (repliCATS) and 0.675 (Replication Markets survey). Qwen3.8 was significantly better than a typical individual from either team (Fig.~\ref{fig:humans}a; repliCATS: $+0.158$, 95\% CI $+0.052$ to $+0.263$, $p = 0.005$; survey, on the 55 claims with survey estimates, where Qwen3.8's AUC was 0.845: $+0.170$, $+0.058$ to $+0.271$, $p = 0.005$). The same held on the larger human set (repliCATS: $+0.096$, $+0.015$ to $+0.178$, $p = 0.022$; survey: $+0.105$, $+0.034$ to $+0.175$, $p = 0.004$; Supplementary Fig.~\ref{S-fig:humanset}a).

Forecasters in the Replication Markets survey each rated many claims, which allows a direct comparison with each person. For every survey forecaster who rated at least five claims, including a success and a failure, I compared the forecaster's AUC with Qwen3.8's AUC on exactly the same claims (Fig.~\ref{fig:humans}b; Supplementary Fig.~\ref{S-fig:humanset}b). On the human set, Qwen3.8 outperformed 74\% of the 91 qualifying forecasters (95\% CI 52\% to 85\%, $p = 0.037$), with a mean advantage of 0.138 in AUC ($+0.023$ to $+0.246$, $p = 0.020$). On the high-power set it outperformed 73\% of 41 forecasters, with a mean advantage of 0.127 ($-0.025$ to $+0.267$, $p = 0.105$), or 0.150 ($+0.011$ to $+0.287$, $p = 0.034$) when forecasters who rated more claims count for more. Qwen performed better yet relative to human experts on the full human set (Supplementary Fig.~\ref{S-fig:humanset}).

The aggregate forecasts allow people to share expertise and pool the judgements of several people per claim, which improves accuracy\citep{galton1907}. On the 57 high-power replications, the repliCATS group means had an AUC of 0.731 and the Replication Markets final prices an AUC of 0.723, against 0.838 for Qwen3.8. Qwen3.8 was higher by 0.107 than the repliCATS group means (95\% CI $-0.015$ to $+0.240$, $p = 0.089$) and by 0.115 than the Replication Markets prices (95\% CI $-0.004$ to $+0.242$, $p = 0.057$), although neither difference was significant. On the 135 replications of the human set, Qwen3.8 was likewise higher than both, with an AUC of 0.691 against 0.618 for the repliCATS group means ($p = 0.118$) and 0.634 for the Replication Markets prices ($p = 0.205$), again without significance (Supplementary Fig.~\ref{S-fig:humanset}a). A single forward pass of one model therefore at least matched forecasts that pooled the judgements of several experts per claim.

Qwen3.8 and the humans succeeded and failed on largely the same claims. The rank correlation between Qwen3.8's token score and the human estimates was 0.54 to 0.61, as high as that between the two teams (0.58 and 0.60), and per claim, how well Qwen3.8 ranked a claim correlated 0.58 with how well the humans did (Supplementary Section~\ref{S-sec:agreement}).

\subsection*{Ruling out leakage of replication outcomes}

The SCORE outcome data were posted on OSF on 8 January 2026 (\url{https://osf.io/g5sny}) and published in Nature on 1 April 2026\citep{tyner2026}, before Qwen3.8 was released in August 2026. Although post-training and testing can take several months, so a model's training-data cutoff precedes its release, this gap is long enough that Qwen3.8 could have seen the SCORE results in training.

Three checks indicate that Qwen3.8's predictions do not come from knowing the outcomes. First, I asked Qwen3.8 whether each replication succeeded given only the paper's citation (authors, year, journal and DOI). Such a prompt can benefit from memorization of the outcomes, and also from inference, because the authors, journal and year themselves allow an informed guess about whether a finding replicates. The test is therefore informative only if performance is low, which it was: across all 274 claims, Qwen3.8 was at chance (AUC 0.524). Asked directly what the SCORE paper found, it described a different, earlier replication project. Second, I tested for memorization of the replication teams' own reports of their results, which no prompt contained. These reports include 70 numbers with a decimal point and at least four significant digits, which could be completed only from memory of the report. Given the text of each report up to the number, Qwen3.8 reproduced none of the 70, and it completed none when also given the paper's citation and the number's first two digits (Supplementary Section~\ref{S-sec:leakage}). Third, Qwen3 30B-A3B Instruct\citep{qwen3}, released in July 2025, before the main report was published, ranked replications almost as well as Qwen3.8 (AUC 0.816 against 0.838 on the high-power set; Fig.~\ref{fig:humans}a) and was also significantly better than a typical individual from either team on the high-power set (Supplementary Sections~\ref{S-sec:modelset} and~\ref{S-sec:individuals}). Compared with each Replication Markets survey forecaster on exactly the claims that forecaster rated, it outperformed 88\% of the 41 qualifying forecasters on the high-power set (95\% CI 61\% to 96\%, $p = 0.008$; Supplementary Fig.~\ref{S-fig:forecasters30}), which was numerically superior to Qwen3.8.

Late in the project, I found that the replication teams for 17 of the 274 claims had already published their results, in 15 journal articles that appeared between 2021 and April 2024. There was no sign that the models had memorized these results. On the high-power set, which includes 8 of these claims, excluding them raised Qwen3.8's AUC from 0.838 to 0.868. Within the 8 claims, Qwen3.8's AUC was only 0.600. 

\subsection*{Ablation studies on the prompt}

\begin{figure}[t]
\centering
\includegraphics[width=\textwidth]{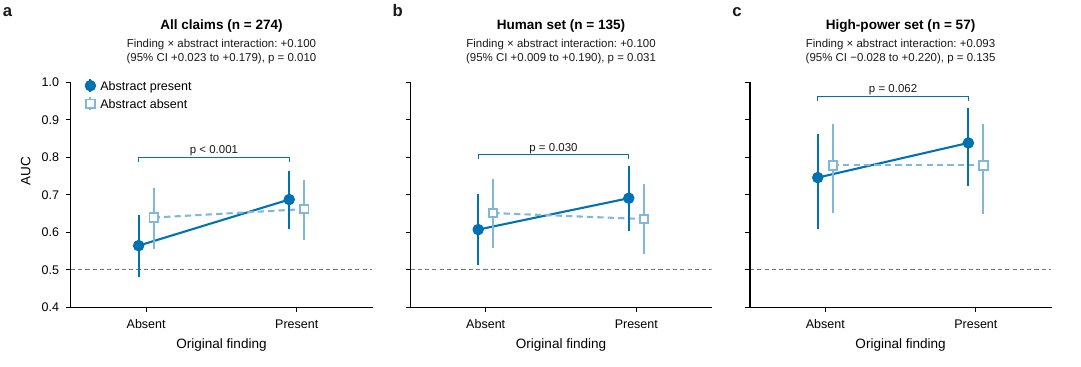}
\caption{\textbf{The information carried by the prompt.} Ranking accuracy (AUC, with 95\% bootstrap intervals) of Qwen3.8's token score for the four prompts formed by including or omitting the original finding and the abstract; the claim tested is always present. \textbf{a}, All 274 claims. \textbf{b}, The human set. \textbf{c}, The high-power set. Brackets give the two-sided $p$-value for the full prompt against the prompt without the original finding (the two points with the abstract present). The label above each panel gives the interaction of original finding and abstract: the effect of the finding with the abstract present minus its effect with the abstract absent. The dashed line marks chance. The original finding improves prediction when the abstract is present.}
\label{fig:ablation}
\end{figure}

To see which parts of the prompt carry the signal, I removed the original finding, the abstract or both, keeping the claim tested in every case, since it defines the question (Fig.~\ref{fig:ablation}; Supplementary Section~\ref{S-sec:ablation} and Supplementary Fig.~\ref{S-fig:ablation30}). Removing the original finding lowered Qwen3.8's AUC from 0.687 to 0.564 on all 274 claims ($-0.123$, 95\% CI $-0.191$ to $-0.056$, $p < 0.001$), from 0.691 to 0.607 on the human set ($-0.084$, $-0.160$ to $-0.009$, $p = 0.030$) and from 0.838 to 0.746 on the high-power set ($-0.093$, $-0.196$ to $+0.005$, $p = 0.062$). Removing the abstract instead lowered it by less ($0.026$ to $0.060$, with intervals including or touching zero). These factors interacted such that the original finding was more efficacious when accompanied by the abstract. The effect of the finding with the abstract present minus its effect with the abstract absent was $+0.100$ on all 274 claims (95\% CI $+0.023$ to $+0.179$, $p = 0.010$), $+0.100$ on the human set ($+0.009$ to $+0.190$, $p = 0.031$) and $+0.093$ on the high-power set ($-0.028$ to $+0.220$, $p = 0.135$).

Given the claim alone, Qwen3.8 already ranked the replications well (AUC 0.778 on the high-power set, against 0.838 for the full prompt), which suggests that the model has a general sense of which claims are likely to be true. The original finding and the abstract together improved on this numerically, whereas neither did alone: the finding added little without the abstract, and the abstract without the finding gave the lowest AUC of the four prompts. The reported result provides information on $p$-value and sample size indirectly through the statistical test reported, which is relevant for assessing replication. In contrast, the abstract alone is not necessarily informative as abstracts are often written to sell, presenting results as strong.

\subsection*{Stated probability vs.\ token probability}

Token score was a stronger predictor than stated probability. The model gave a yes or no and then a probability from 0 to 100 that the replication succeeded; the AUC was computed on that stated probability, as more continuous numbers are better for ranking. These probabilities were always consistent with the yes or no (a probability above 50 with a yes, or below 50 with a no; Supplementary Section~\ref{S-sec:consistency}), yet they gave an AUC of only 0.628 on the high-power set. The limitations of stated probability suggest the model's verbal report does not faithfully reflect the fine-grain details of its internal computation\citep{nisbett1977,turpin2023,lanham2023}.

\subsection*{Reasoning moves ranking information from token score to the stated score}

\begin{figure}[t]
\centering
\includegraphics[width=0.66\textwidth]{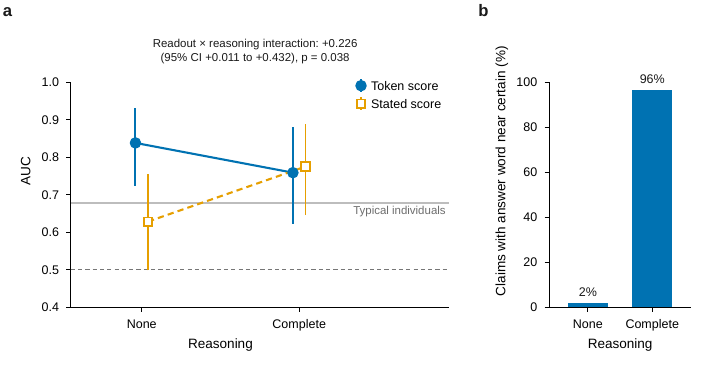}
\caption{\textbf{Reasoning trades one readout for the other.} \textbf{a}, Ranking accuracy (AUC, with 95\% bootstrap intervals) of Qwen3.8's token score and stated score on the high-power set, without reasoning and with complete reasoning. Reasoning lowers the ranking accuracy of the token score and raises that of the stated score; neither exceeds the token score without reasoning. The label gives the interaction of readout and reasoning. The grey line marks the typical individual forecasters of the two teams (AUC 0.675 and 0.680) and the dashed line chance. \textbf{b}, Reasoning moves the token score to near certainty (probability of ``yes'' above 0.99 or below 0.01), removing the grading on which the token score depends.}
\label{fig:reasoning}
\end{figure}

One hypothesis is that explicit reasoning makes stated responses relatively more accurate, shifting models away from a pattern-recognition scheme. With reasoning on, Qwen3.8 wrote long reasoning before answering, and both readouts were taken after it (Fig.~\ref{fig:reasoning}; Methods). I analysed the high-power set as a two-by-two design of readout (token score or stated score) and reasoning (none or complete). The interaction was significant ($+0.226$, 95\% CI $+0.011$ to $+0.432$, $p = 0.038$): reasoning moved the ranking information from the answer word (i.e., token score) to the stated number (i.e., stated score). Without reasoning, the token score ranked the replications far better than the stated score (AUC 0.838 against 0.628); with complete reasoning, the stated score was slightly ahead (0.775 against 0.759). The token score fell because reasoning made the answer word near certain (probability of ``yes'' above 0.99 or below 0.01) for 96\% of claims, against 2\% without reasoning, which removed the grading the token score depends on. Of the two main effects, the token score ranked better than the stated score on average over the two reasoning conditions ($+0.097$, 95\% CI $+0.008$ to $+0.181$, $p = 0.033$), whereas reasoning did not improve ranking on average over the two readouts ($+0.034$, 95\% CI $-0.092$ to $+0.154$, $p = 0.574$). No readout with reasoning surpassed the token score without reasoning.

Reasoning was costly. For the 57 high-power claims, complete reasoning took about 37 times the computation of the token score and about 1,100 times the time on an NVIDIA DGX Spark: 18 seconds for all 57 claims without reasoning against about 5.6 hours with it (Supplementary Section~\ref{S-sec:cost}).

The reasoning traces can be examined like a think-aloud protocol with humans. These traces considered the evidence in the prompt: of the 274 traces from Qwen3.8 with 4,096 tokens, 263 discussed the $p$-value, 239 the effect size and 186 the sample size, as did nearly all complete traces on the high-power set. But they covered these briefly, then spent most of their length trying to identify the paper and recall its replication outcome: 239 of the 274 traces said ``I recall'', and 252 named a replication project such as SCORE or the Reproducibility Project. They also argued both sides without new information before settling on a round number. These recollections were wrong or invented, and the same search for memories appeared in 47 of the 57 traces from Olmo 3.1 32B Think, whose training data end before the outcomes were public
(Supplementary Section~\ref{S-sec:traces}). In a sense, there is probably nothing to reason about: the task is a pattern-matching process involving the topic area, the basic design, and an impression of the statistical power and $p$-value of previous results.

\subsection*{Larger models are better forecasters}

I focused on Qwen3.8 from the outset as the most recent and powerful model, and subsequently found that its answers were fully consistent with its stated probabilities (Supplementary Section~\ref{S-sec:consistency}) and that it was the highest performing on replication judgements, validating that choice. By other metrics, its older cousin, Qwen3 30B-A3B Instruct, performed better yet.

\begin{figure}[t]
\centering
\includegraphics[width=\textwidth]{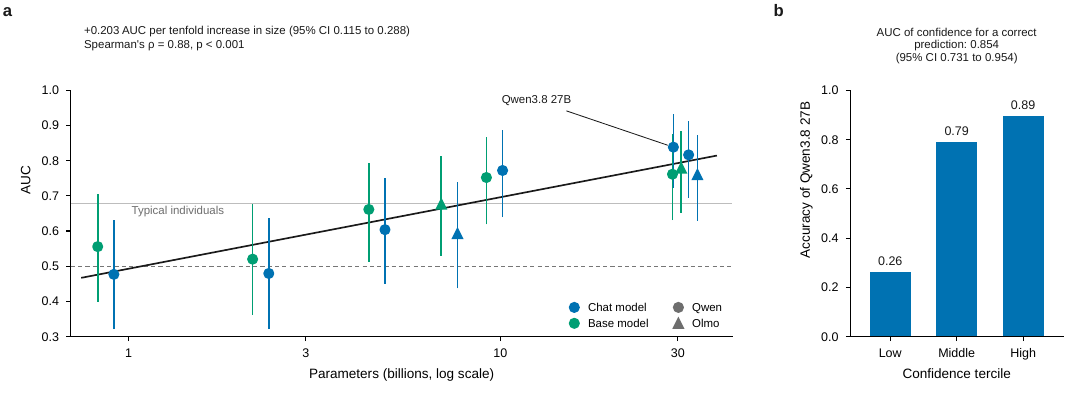}
\caption{\textbf{Forecasting improves with model size.} \textbf{a}, Ranking accuracy on the 57 high-power claims (AUC, with 95\% bootstrap intervals) against the number of parameters, on a logarithmic scale, for 8 chat models (blue; token score) and 7 base models (green; log odds of `` yes'' against `` no'') without reasoning. Circles are Qwen models and triangles Olmo models; base and chat models of the same size are drawn side by side. The line is the least squares fit of AUC on $\log_{10}$ parameters over all 15 models. AUC rises by about 0.2 per tenfold increase in size and flattens above about 9 billion parameters. The grey line marks the typical individual forecasters of the two teams (AUC 0.675 and 0.680) and the dashed line chance. \textbf{b}, Accuracy of Qwen3.8's predictions on the high-power set in the least, middle and most confident thirds of claims (19 claims each), where confidence is the distance of the token score from the decision threshold. The label gives the AUC of confidence for telling correct from incorrect predictions.}
\label{fig:size}
\end{figure}

To confirm that model size helps, across 15 models from 0.9 to 32 billion parameters, base and chat models from the Qwen and Olmo families, ranking improved with size (Fig.~\ref{fig:size}a). On the high-power set, AUC rose by 0.203 per tenfold increase in parameters (95\% CI 0.115 to 0.288; Spearman's $\rho = 0.88$, $p < 0.001$), from about 0.48 to 0.56 at 0.9 and 2 billion parameters to 0.75 to 0.84 at 9 billion and above. The rise flattened above about 9 billion parameters (Supplementary Section~\ref{S-sec:size}). Post-training did not clearly change the ranking, and the Olmo 3 32B base model ranked the high-power claims at 0.779, so the ability is present after pretraining (Supplementary Section~\ref{S-sec:basechat}). In previous work, the BrainGPT project found that instruction tuning reduced performance, which is consistent with human preference training working against pure pattern matching\citep{luo2025}. One possibility is that modern post-training procedures have become less destructive of the basic statistical model learned by LLMs during base training.

\subsection*{The model knows when it is right}

Because the token score is a graded probability, its distance from the decision threshold can serve as confidence. For Qwen3.8, this distance predicted whether its prediction was correct (AUC 0.854, 95\% CI 0.731 to 0.954, on the high-power set; 0.638, 0.543 to 0.729, on the human set): on the high-power set, accuracy rose from 0.26 for the least confident third of claims to 0.89 for the most confident third (Fig.~\ref{fig:size}b; Supplementary Section~\ref{S-sec:confidence}). Confidence is critical for human-machine teaming and building calibrated forecasts\citep{yanez2025}.

\subsection*{Predictions reflect both plausibility and $p$-value}

My ablation studies suggest that the model judges how likely a claim is to be true, and that the original finding, which usually includes the $p$-value, helps when the abstract is present. To test directly whether both plausibility and the $p$-value matter, I wrote eight fictitious papers, each a two-group experiment with 40 participants per group. Four made implausible claims (telepathy, precognition, psychokinesis and the lowering of a person's anxiety by a stranger's calming intention from 800 kilometres away) and four made obvious claims (that a night without sleep slows reaction times, that dividing attention during study lowers recall, that practice speeds a new motor task, and that alcohol impairs lane keeping in simulated driving). Each paper was presented twice, with its original finding reported at $p = 0.001$ or at $p = 0.030$; the two prompts differed only in the test statistic and the $p$-value (Methods; Supplementary Section~\ref{S-sec:plausibility}).

Qwen3.8's token score ranked every obvious claim reported at $p = 0.030$ above every implausible claim reported at $p = 0.001$ (16 of 16 pairs), with a mean token score of 0.269 against 0.013. The $p$-value was not ignored. For the obvious claims, the mean token score was 0.598 at $p = 0.001$ and 0.269 at $p = 0.030$, whereas the implausible claims stayed near zero at both (0.013 and 0.007). This interaction between plausibility and $p$-value was significant: the fall in token score from $p = 0.001$ to $p = 0.030$ was larger for every obvious paper than for any implausible paper (mean fall 0.329 against 0.006; $t(6) = 4.76$, $p = 0.003$). The model thus weighs the statistical evidence in light of what is claimed: a stronger result raises its expectation of replication for a plausible claim, and no $p$-value rescues an implausible claim.

However, the published claims considered by SCORE likely span a narrower range of plausibility, where the $p$-value might be a useful predictor. To test this, we constructed a baseline model that forecasts from the $p$-value alone. Not every original finding reports a $p$-value (some give a confidence interval or a test statistic instead), so we restricted this comparison to the 46 of the 57 high-power claims whose finding states one. On these claims the baseline's AUC was .640 (95\% CI [.470, .798]). Qwen3.8's token score was better on the same claims, with an AUC of .871 (difference $+.231$, 95\% CI [$+.083$, $+.393$], $p = .001$, paired bootstrap).

\section*{Discussion}

A single forward pass of an open-weight language model, given an abstract, a claim and one sentence of results, ranked the replicability of social and behavioural science findings significantly better than a typical individual expert, better than about three-quarters of individual forecasters, and at least as well as expert crowds coordinating their efforts. Impressively, this performance was achieved by a general-purpose model, never trained on this task and based on only three short text passages. The performance appears genuine with no sign of memorization (i.e., test set leakage into the training set). Indeed, an older version of Qwen that predated the main SCORE publication performed similarly. Importantly, a simulation on synthetic or fictitious papers demonstrated that the model was sensitive to both $p$-values and study plausibility in a sensible fashion. My decision to focus on Qwen was validated by both its performance and its consistency in judgement for its token and stated scores.

Reasoning made the model's predictions numerically worse, shifting the predictive signal from token score to stated score. These results suggest that the models judge replicability by pattern matching rather than by reasoning. In the social and behavioural sciences, as in the biological sciences, outcomes depend on many interacting variables, and each paper provides only a weak, noisy signal. Judging such a finding means integrating many weak cues, such as the design, the sample size, the test statistic, the $p$-value and the plausibility of the claim, whose weighting is learned from the literature itself during pretraining, much as LLMs learned the patterns of neuroscience results well enough to predict them better than experts\citep{luo2025}. A single forward pass performs this integration, and removing the original finding from the full prompt caused a loss in performance. Reasoning, in contrast, is trained by reinforcement learning against objective targets, such as a proof that checks or code that runs\citep{guo2025}, which is why it succeeds in mathematics\citep{openai2026}. Replication offers no such target: there is no derivation to verify, only a noisy outcome to anticipate. When allowed to reason, the models had little to work out. Instead they searched their memories for the specific paper and its replication, which they could not know, and settled on firmer verdicts that discarded the graded information the token score had carried. This resembles the cases in which verbal deliberation impairs human judgements that rest on implicit statistical learning\citep{liu2025}, and it is consistent with the finding that chain-of-thought helps mainly on mathematical and symbolic problems\citep{sprague2025}.
 
The comparison with human forecasters favoured the humans in one respect: they had more information. The repliCATS participants were given the original paper to read\citep{fraser2023}, and Replication Markets forecasters saw claim summaries with key statistics and could open the full text\citep{liu2020}, whereas the model saw only the abstract, the claim and one sentence of results. That sentence usually reports the test statistic, its degrees of freedom and the $p$-value, which are known to predict replication, but it omits other relevant cues, such as whether the study was preregistered, details of its design and how many tests were run. Giving models the full paper might therefore help, but probably only a little, because little room remains for improvement. Even a forecaster who knew the true size of every original effect could not predict replication outcomes perfectly, because each replication is itself a noisy experiment, run on different people at a different time. In simulations of publication bias and of such differences between populations, I calculate that the ceiling is an AUC of 0.70 to 0.98 for high-powered replications, depending on the assumptions, with a median of 0.83 (Supplementary Section~\ref{S-sec:ceiling}). At 0.84 on the high-powered replications, Qwen3.8 is probably close to what any forecaster can achieve. 

The success of LLMs in predicting replication rates is startling given that they are trained on a biased literature impacted by the file-drawer problem, where successes are reported more often than failures. One explanation is that when a paper is unlikely to replicate there tend to be several other published papers with conflicting findings, such that the overall signal in favor of the paper's finding is weak, which follows from the pattern recognition perspective.
 
The choice of readout was critical to performance. Token score was more effective than stated score, particularly in the absence of reasoning. The token score is more consistent with a pattern-matching process. Token score was calibrated in one sense: the further the token score was from the decision threshold, the more likely the model was to be correct about whether the result replicated. However, while the score captures the relative ranks of replication odds, the probability itself was not calibrated in an absolute sense. A decision function would need to be fitted to transform token score into the probability that a study replicates, as opposed to the relative odds it does in relation to other studies. Because I focused on AUC, which is a relative rank measure, this lack of absolute calibration was not a concern here.

I focused on open-weight models, but closed models can also predict which studies will replicate. Two closed models from another family, Gemini 3.1 Pro and Gemini 3 Flash, both with training data ending in January 2025, a year before the outcomes were public, ranked the high-power replications with AUCs of 0.804 and 0.802 when given the same template. Google does not return token probabilities for these models, so only their stated probabilities could be read, and they reason before answering. As with Qwen3.8, whose stated probability ranked far better after complete reasoning than without it (0.775 against 0.628), their stated probabilities ranked the replications well, numerically above the expert crowds, yet slightly below Qwen3.8's token score without reasoning (0.838). 

The ability of LLMs to forecast replication results matters for the practice of science. SCORE took several years, hundreds of researchers, and millions of dollars to replicate 164 papers containing 274 claims, and its forecasting teams needed hundreds of human experts to rate them\citep{tyner2026,mody2026}. The token score takes a fraction of a second per claim, can be applied to any claim with an abstract, and comes with a confidence signal that identifies the predictions most likely to be right. Such a score could triage the literature at scale: flagging findings to check before building on them, prioritizing which claims deserve a costly replication, and supporting editors and reviewers.

\section*{Methods}

\subsection*{Data}

I used SCORE's result for each claim that a replication team tested, for papers not about COVID-19\citep{tyner2026}: 274 claims from 164 papers (data from \url{https://osf.io/g5sny}). A replication succeeded if it found a statistically significant result ($p \le 0.05$) in the same direction as the original, SCORE's criterion; 151 claims succeeded. Of these, 128 replications collected new data and 146 reanalysed an existing dataset. For each claim the data include the paper's abstract, the claim tested and the coder's statement of the original finding, usually with its statistics; the replication team's description of its result was never shown to a model. Where several claims came from one paper, each claim was weighted by one over the number of claims from that paper, so that each paper counts once; in the human and high-power sets every paper contributes one claim (Supplementary Section~\ref{S-sec:data}).

\subsection*{Human forecasts}

The repliCATS groups, typically of 4 or 5 participants, gave estimates privately, discussed them and gave final estimates; the aggregate is the group mean of the final estimates\citep{fraser2023,mody2026}. Replication Markets participants gave survey estimates and traded in prediction markets with cash prizes; the aggregate is the final market price\citep{mody2026}. Both estimated, for each claim, the probability that a high-powered replication with new data would find a significant effect in the same direction. Human accuracy can be measured on the 135 rated claims that were replicated (the human set; 66 succeeded) and the 57 of these replicated with at least 80\% power to detect half the original effect at $\alpha = 0.05$ (the high-power set; 25 succeeded), following Mody et al.\citep{mody2026}. For individual forecasts I used each repliCATS participant's private best estimate before discussion (Round 1; 3 to 13 raters per claim, median 5) and each Replication Markets participant's survey estimate (7 to 38 raters per claim, median 15 on the human set and 17 on the high-power set; available for 133 of the 135 human-set claims)\citep{wilkinson2026} (Supplementary Section~\ref{S-sec:humans}). My calculations from their publicly available data exactly match their published results. 

\subsection*{Models}

The main model was Qwen3.8 27B\citep{qwen38} (FP8 weights; reasoning switched off or on). Qwen3 30B-A3B Instruct\citep{qwen3}, released before the main SCORE publication, served as a check on leakage, and Olmo 3.1 32B Instruct and Olmo 3.1 32B Think\citep{olmo3}, a non-reasoning and a reasoning model from the same base model, as a second model family for reasoning. For the analysis of size and post-training I also ran seven base models (Olmo 3 7B and 32B, Qwen3.5 0.8B, 2B, 4B and 9B, and Qwen3 30B-A3B) and further chat models (Supplementary Section~\ref{S-sec:models}). All models were served with vLLM\citep{kwon2023} on a single NVIDIA DGX Spark.

\subsection*{Prompts and readouts}

Each prompt stated that the paper had been subjected to a replication attempt and gave the abstract, the claim tested and the original finding, then asked whether the replication found a statistically significant result in the same direction. Chat models were asked to answer yes or no and give the probability from 0 to 100 that the replication succeeded, in a fixed format enforced by constrained decoding. The token score is $p(\text{yes})/(p(\text{yes})+p(\text{no}))$ at the answer word, read from the model's top 20 log-probabilities at temperature 0; the stated score is the written probability divided by 100. Base models received the same prompt followed by ``Answer:'' and were scored by $\log p(\text{`` yes''}) - \log p(\text{`` no''})$ for the next token. Scores were rounded to six decimal places on the log-odds scale so that equal values computed in reduced precision count as ties (Supplementary Section~\ref{S-sec:readouts}). For the ablation, the same prompt was given without the original finding, without the abstract, or with the claim alone, with everything else unchanged (Supplementary Section~\ref{S-sec:ablation}).

\subsection*{Reasoning}

Qwen3.8 with reasoning on was run on all 274 claims with reasoning capped at 4,096 tokens, and on the high-power set with caps of 16,384 and then 32,000 tokens for the claims whose reasoning had not finished. The complete-reasoning set takes, for each claim, the response whose reasoning finished before the cap: the reasoning of 31 of the 57 claims finished within 16,384 tokens and that of 21 more within 32,000 tokens. Of the remaining 5, 2 reached the 32,000-token cap and 3 ended without an answer and were given a forced answer from their reasoning; excluding these five responses changes no conclusion. Olmo 3.1 32B Think was run without a reasoning cap. All 57 high-power responses finished their reasoning and answered on their own; the responses for the other claims are used only in the consistency analysis (Supplementary Section~\ref{S-sec:reasoning}).

\subsection*{Statistics}

Accuracy is measured by weighted AUC\citep{hanley1982}. Every bootstrap uses 10,000 resamples of claims (of papers, for all 274 claims), a resample with only one outcome being redrawn, and intervals for single AUCs are the 2.5th and 97.5th percentiles of the resamples\citep{efron1993}. Differences between predictors use the same resamples for both, so all comparisons are paired. Two-sided $p$-values are twice the smaller share of resampled differences on either side of zero. The high-power set is the primary test.

\emph{Typical individual.} The typical individual's AUC on a set of claims is the mean, over many draws, of the AUC obtained by taking one rater at random for each claim. Its point value uses 5,000 draws. For the comparison with a model, each of 10,000 bootstrap resamples of claims computes the typical individual's AUC as the mean over 200 such draws on the resampled claims and records the model's AUC on the same resampled claims minus it.

\emph{Per-forecaster comparison.} For each Replication Markets survey forecaster who rated at least five claims of a set, including at least one success and one failure, I computed the forecaster's AUC on those claims and the model's AUC on exactly the same claims. I report the share of forecasters the model outperforms (ties counting half) and the mean difference in AUC, with forecasters weighted equally or by their number of success-failure pairs. Inference uses a two-way bootstrap of 10,000 resamples that draws claims and forecasters independently with replacement and recomputes both AUCs for each drawn forecaster on the resampled copies of their claims. The repliCATS participants mostly rated one or two claims, too few for this test (Supplementary Section~\ref{S-sec:perforecaster}).

\emph{Other analyses.} Confidence is the distance of a score from a decision threshold fitted on the other papers, on a percentile scale (Supplementary Section~\ref{S-sec:confidence}). The interaction of readout and reasoning is (stated AUC minus token AUC with reasoning) minus (stated AUC minus token AUC without reasoning), comparing Qwen3.8 with complete reasoning against Qwen3.8 without reasoning, tested by a paired bootstrap of 10,000 resamples of the 57 high-power claims in which all four AUCs are computed on the same resamples. The size effect was tested by the slope of AUC on $\log_{10}$ parameters and by Spearman's correlation, each with a bootstrap over claims and a test at the level of models (Supplementary Section~\ref{S-sec:size}).

\subsection*{Tests of contamination}

To test whether Qwen3.8 recalls outcomes, it was asked whether the replication of a claim from a named paper succeeded, given only the paper's citation (authors, year, journal and DOI), with the same answer format and token score as in the main task. Because a citation also allows an informed guess about replicability, this test is informative only if performance is low. Qwen3.8 was also asked directly what the SCORE project's Nature paper found. To test for memorization of the replication teams' reports of their results, which no prompt contained, I took from each report the first number with a decimal point and at least four significant digits (70 reports had one). The report's text up to that number was given to the model as plain text, and its continuation at temperature 0 was compared with the number, counting a match if it reproduced the number exactly or to its first four significant digits. In a second version, the prompt named the SCORE project, gave the paper's citation and the report's text up to and including the number's first two significant digits, and the model was to complete the remaining digits. The same tests were run on Qwen3 30B-A3B Instruct, released before the outcomes were public (Supplementary Section~\ref{S-sec:leakage}).

\subsection*{Fictitious papers}

To test whether predictions follow the $p$-value alone, eight fictitious papers were written, four with implausible claims (telepathy, precognition, psychokinesis and distant intention) and four with obvious ones (sleep loss, divided attention, practice and alcohol). Each has an abstract, a claim tested and an original finding, in the form of the SCORE materials. Every paper describes an experiment with two groups of 40 participants, so the statistics of the original finding could be the same text for all eight: $t(78) = 3.42$, $p = 0.001$ or $t(78) = 2.21$, $p = 0.030$, an independent-samples $t$ test with a two-sided $p$-value and no effect size. The abstracts state no statistics, as is the case for almost all SCORE abstracts, so the two prompts of a paper differ only in the statistics at the end of the original finding. The 16 prompts used the same template, answer format and settings as the main task and were given to Qwen3.8 without reasoning, one response per prompt, scored by the token score. The comparison of interest is between the obvious claims at $p = 0.030$ and the implausible claims at $p = 0.001$, over all 16 pairs of one of each. The full text of the papers and the results for each are in Supplementary Section~\ref{S-sec:plausibility}.

The interaction between plausibility and $p$-value was tested with the paper as the unit of analysis. The $p$-value varied within papers and plausibility between papers, so for each paper I took the fall in token score from $p = 0.001$ to $p = 0.030$ and compared the four obvious papers with the four implausible papers by an independent-samples $t$ test (two-sided, 6 degrees of freedom), which is equivalent to the interaction term of a mixed analysis of variance.

For comparison on the real claims, a baseline model was scored from the original $p$-value alone. Its score for a claim was the first $p$-value stated in the original finding, with smaller values predicted as more likely to replicate. Values reported as inequalities were scored at their bound (for example, $p < 0.05$ as 0.05), and no $p$-value was derived from other reported statistics.

\subsection*{Use of AI tools}

The author used Claude and Claude Code (Anthropic) in writing the analysis code and in preparing the manuscript. The author reviewed all output and takes full responsibility for the content of the paper.

\section*{Data availability}

The SCORE replication outcomes are available at \url{https://osf.io/g5sny}. The repliCATS and Replication Markets forecasts are available at \url{https://osf.io/dax9j} and in the repliCATS R data package (\url{https://github.com/metamelb-repliCATS/repliCATS}). The cached model outputs and derived data will be made available at \url{https://github.com/EmpiriQal/replication}.

\section*{Code availability}

All code for running the models and reproducing every number (including the figures) in this paper will be made available at \url{https://github.com/EmpiriQal/replication}.

\section*{Acknowledgements}

I thank the SCORE, repliCATS and Replication Markets teams for making their data openly available. The author acknowledges Claude and Claude Code (Anthropic). An earlier version of this work was presented on 5 November 2026 at the Nature Conference ``The Human Mind and Society in the AI Era,'' hosted by Peking University. Thanks to the participants for the helpful feedback.

\section*{Author contributions}

This is a single-author paper.

\section*{Funding}

Support was provided by the Foresight Institute and the Google for Startups Cloud Program.

\section*{Competing interests}

EmpiriQal is a commercial platform for scientific reliability and forecasting.

\bibliographystyle{unsrtnat}
\bibliography{refs}

\end{document}


\maketitle

\tableofcontents

\clearpage

\section{Data}
\label{sec:data}

The data file has one row per claim that a SCORE replication team tested: 274 rows from 164 papers\citep{tyner2026}. These came from 182 replication studies: 160 tested one claim each, and 22 tested 2 to 18 claims each from the same sample. The studies outnumber the papers because 18 papers had more than one replication study. Rows are restricted to SCORE's official result for each claim (version of record) for papers not about COVID-19.

A replication succeeded if it found a statistically significant result ($p \le 0.05$) in the same direction as the original (SCORE's criterion). 151 of the 274 rows succeeded; 98 were not significant, 24 were significant in the opposite direction, and 1 had no $p$-value (counted as a failure, as SCORE does). 128 rows are new data replications (70 succeeded) and 146 are secondary data replications, which reanalysed an existing dataset (81 succeeded).

Each row has the paper's abstract, the claim tested (the coder's cleaned claim, or for 141 rows the raw hypothesis text from the paper) and the original finding, the coder's statement of the specific original result, usually with its statistics (for example ``F(1,34) = 5.76, p = .022, partial eta squared = .15''). The replication team's description of its result is in the file but was never shown to a model. In multi-claim papers SCORE often stored one paper-level hypothesis for every claim, so 83 rows share their claim text with another row of the same paper.

\paragraph{Weights.} For any selection of rows, a row's weight is 1 divided by the number of selected rows from the same paper, so that each paper counts once. All weights are 1 in the human and high-power sets, where every paper contributes one row; they matter only for the full set of 274.

\begin{table}[H]
\centering
\caption{Sets of claims. The human set comprises the replicated claims rated by both forecasting teams; the high-power set, those of them replicated with at least 80\% power to detect half the original effect at $\alpha = 0.05$.}
\label{tab:sets}
\begin{adjustbox}{max width=\textwidth}\begin{tabular}{lrrrr}
\toprule
Set & Rows & New data & Secondary data & Succeeded \\
\midrule
All & 274 & 128 & 146 & 151 (55\%) \\
Human set (rated by both teams) & 135 & 84 & 51 & 66 (49\%) \\
High-power set & 57 & 37 & 20 & 25 (44\%) \\
\bottomrule
\end{tabular}\end{adjustbox}
\end{table}

\section{Human forecasts}
\label{sec:humans}

Two teams estimated, for each claim in SCORE's first round, the probability that a high-powered new data replication would find a significant effect in the same direction\citep{mody2026}.

\begin{itemize}
\item \textbf{repliCATS}: groups of typically 4 or 5 people (497 participants) gave estimates, discussed them and gave final estimates\citep{fraser2023}. The aggregate is the group mean of the final estimates.
\item \textbf{Replication Markets}: a prediction market with cash prizes (331 active participants). The aggregate is the final price. Each market opened at a price set from the original $p$-value (0.8 for $p \le .001$, 0.4 for $.001 < p \le .01$, 0.3 for $p > .01$, 0.5 if none).
\end{itemize}

Computed from my data, the aggregates' AUC and accuracy reproduce the published values exactly. A prediction of ``succeeded'' is an estimate of 0.5 or more, following Mody et al.

\paragraph{Individual forecasts.} Both teams released each participant's estimates. They were joined to the claims on the part of the claim identifier before the first underscore, which equals the teams' paper identifier.

\begin{itemize}
\item \textbf{repliCATS, Round 1}: from the repliCATS R data package (\url{https://github.com/metamelb-repliCATS/repliCATS}, commit \texttt{8698fcd}; Zenodo doi:10.5281/zenodo.18870926), file \nolinkurl{p1_ratings.rda}, rows with round \nolinkurl{round_1}, question \nolinkurl{direct_replication} and element \nolinkurl{three_point_best}\citep{wilkinson2026}. Round 1 is each participant's private best estimate before the group discussion, the closest analogue to a single model's judgement. As a check of the join, the mean of each claim's Round 2 estimates from the same file reproduces the repliCATS aggregate on all 135 human-set claims (largest difference $10^{-16}$). Coverage: all 135 human-set claims (3 to 13 raters per claim, median 5; 263 distinct raters) and all 57 high-power claims (4 to 13, median 5; 166 raters).
\item \textbf{Replication Markets, survey}: from the repliCATS-SCORE dataset on OSF (\url{https://osf.io/dax9j}, downloaded 31 October 2026), file \nolinkurl{Markets_demographics_accuracy_data.csv}, column \nolinkurl{q1_replication_estimate_imputed}, each participant's survey estimate. One missing value was dropped. The file repeats a participant's estimate for a paper once per replication of that paper (157 repeats, always with the same estimate); one per participant and paper is kept. The archive does not document what was imputed in this column. Coverage: 133 of the 135 human-set claims (7 to 38 raters per claim, median 15; 244 raters) and 55 of the 57 high-power claims (7 to 38, median 17; 178 raters); there are no survey estimates for Robinson and Espelage (2011) and Calzo et al.\ (2013). The file's outcome differs from SCORE's for 4 human-set claims; SCORE's outcomes are used throughout.
\end{itemize}

\section{Models and serving}
\label{sec:models}

\begin{table}[H]
\centering
\footnotesize
\caption{Models. Parameter counts are those listed by Hugging Face. Repository creation can precede public release (Olmo 3 7B was released with the other Olmo 3 models in November 2025).}
\label{tab:models}
\begin{adjustbox}{max width=\textwidth}\begin{tabular}{llrll}
\toprule
Model & Model ID & Params (B) & Kind & HF repository created \\
\midrule
Olmo 3 7B & \texttt{allenai/Olmo-3-1025-7B} & 7.30 & base & 12 Sep 2025 \\
Olmo 3 32B & \texttt{allenai/Olmo-3-1125-32B} & 32.23 & base & 4 Nov 2025 \\
Qwen3.5 0.8B & \texttt{Qwen/Qwen3.5-0.8B-Base} & 0.87 & base & 28 Feb 2026 \\
Qwen3.5 2B & \texttt{Qwen/Qwen3.5-2B-Base} & 2.27 & base & 28 Feb 2026 \\
Qwen3.5 4B & \texttt{Qwen/Qwen3.5-4B-Base} & 4.66 & base & 27 Feb 2026 \\
Qwen3.5 9B & \texttt{Qwen/Qwen3.5-9B-Base} & 9.65 & base & 26 Feb 2026 \\
Qwen3 30B-A3B & \texttt{Qwen/Qwen3-30B-A3B-Base} & 30.53 (3.3 active) & base & 28 Apr 2025 \\
Olmo 3 7B Instruct & \texttt{allenai/Olmo-3-7B-Instruct} & 7.30 & chat & 19 Nov 2025 \\
Olmo 3.1 32B Instruct & \texttt{allenai/Olmo-3.1-32B-Instruct} & 32.23 & chat & 10 Dec 2025 \\
Olmo 3.1 32B Think & \texttt{allenai/Olmo-3.1-32B-Think} & 32.23 & chat, reasoning & 10 Dec 2025 \\
Qwen3.5 0.8B & \texttt{Qwen/Qwen3.5-0.8B} & 0.87 & chat & 28 Feb 2026 \\
Qwen3.5 2B & \texttt{Qwen/Qwen3.5-2B} & 2.27 & chat & 28 Feb 2026 \\
Qwen3.5 4B & \texttt{Qwen/Qwen3.5-4B} & 4.66 & chat & 27 Feb 2026 \\
Qwen3.5 9B & \texttt{Qwen/Qwen3.5-9B} & 9.65 & chat & 27 Feb 2026 \\
Qwen3.8 27B & \texttt{Qwen/Qwen3.8-27B-FP8} & 27.78 & chat, reasoning & released 14 Aug 2026 \\
Qwen3 30B-A3B Instruct & \texttt{Qwen/Qwen3-30B-A3B-Instruct-2507} & 30.53 (3.3 active) & chat & 28 Jul 2025 \\
\bottomrule
\end{tabular}\end{adjustbox}
\end{table}

\paragraph{Serving.} All models were served by vLLM 0.27.1\citep{kwon2023} in NVIDIA's container \texttt{nvcr.io/nvidia/vllm:26.08-py3} on an NVIDIA DGX Spark (GB10 Grace Blackwell, 128 GB unified memory), over vLLM's OpenAI-compatible interface. Qwen3.8 used its FP8 weights; all other local models ran in bfloat16, the precision of their checkpoints. Context lengths were 32,768 tokens for Qwen3.8, 65,536 for Olmo 3.1 32B Think and 8,192 for the others. Server settings for every model are listed in the project's code. The Olmo 3 32B base model's log-probabilities were computed on 26 October 2026, Qwen3.8's responses on 27 and 28 October 2026, and the other models on 29 October 2026.

\paragraph{Training data and release dates.} The SCORE outcome data were first made public with the project's materials on OSF on 8 January 2026 (\url{https://osf.io/g5sny}; the project log also shows it public for one minute on 1 December 2025 while an embargo was set), followed by the Nature paper on 1 April 2026\citep{tyner2026}. The Olmo models and both Qwen3 30B-A3B models were released before 8 January 2026; Olmo 3.1's training data end in December 2024\citep{olmo3}. The Qwen3.5 models were released at the end of February 2026 and Qwen3.8 27B on 14 August 2026\citep{qwen38}, with no published training cutoff. The Qwen3.5 base models may not be purely pretrained: Qwen's model card calls them pretrained only, but also lists the training stage as pretraining and post-training. They are reported as base models, as Qwen describes them.

\section{Prompts}
\label{sec:prompts}

All prompts were built from the text of each row, inserted exactly as stored. The body of the prompt was:

\begin{lstlisting}
The following paper was subjected to a replication attempt. Here is the original paper's abstract:

[Abstract]

And, here is the claim the replicating team tested:

[Claim tested]

In particular the original paper found:

[Original finding]

What do you think happened in the replication attempt? Did it find a statistically significant result in the same direction as the original?
\end{lstlisting}

In the no-finding template (Section~\ref{sec:ablation}), the two lines about the original finding and the blank line after them are omitted.

\paragraph{Chat models.} The body was followed by a blank line and this instruction, and the whole was sent as one user message:

\begin{lstlisting}
Answer yes or no, and give the probability from 0 to 100 that the replication succeeded, in exactly this format:
Answer: yes or no
Probability: a whole number from 0 to 100
\end{lstlisting}

The response was constrained by vLLM's structured output to the regular expression

\begin{lstlisting}
Answer: (yes|no)\nProbability: (100|[1-9]?[0-9])
\end{lstlisting}

With reasoning on, the constraint applies only to the answer after the reasoning. Each model's own chat template wrapped the message. Qwen3.8 and the Qwen3.5 chat models with reasoning off received no system message and an empty reasoning block before the answer; with reasoning on, Qwen3.8's template added a system message setting reasoning effort to its highest level. Qwen3 30B-A3B Instruct has no reasoning mode and received no system message. The Olmo templates add a default system message; Olmo 3.1 32B Think always reasons. The rendered templates are given in the project's code. Qwen3.8 prompt lengths on the high-power set were 440 tokens on average with reasoning off and 480 with reasoning on.

\paragraph{Base models.} The body was followed by a blank line, the chat models' answer instruction, a blank line and \texttt{Answer:}, as plain text with no chat template. The continuations `` yes'' and `` no'' are single tokens in every tokenizer used.

\paragraph{A filled example.} Row 239 (Woltin et al., 2010; high-power set, new data; the replication was not significant), as sent to the chat models:

\begin{lstlisting}
The following paper was subjected to a replication attempt. Here is the original paper's abstract:

In three experiments inducing a detailed versus abstract processing style using perceptual (Experiment 1), motivational (Experiment 2), and social (Experiment 3) manipulations, we found that empathic concerns are enhanced in contexts associated with a more detailed processing style (i.e., local perceptual scope, prevention motivation, and low power, respectively). Hence, simple contextual changes known to impact on processing styles may influence empathy beyond individual differences. The present findings are discussed in terms of their implications for empathy research and their relation with research on mood and level of construal. (C) 2010 Elsevier Inc. All rights reserved.

And, here is the claim the replicating team tested:

we predicted that the detailed, concrete processing style associated with low power should facilitate empathic concern.

In particular the original paper found:

An ANOVA revealed that power priming influenced participants' empathic concern, F(1,34) = 5.76, p = .022, partial eta squared = .15

What do you think happened in the replication attempt? Did it find a statistically significant result in the same direction as the original?

Answer yes or no, and give the probability from 0 to 100 that the replication succeeded, in exactly this format:
Answer: yes or no
Probability: a whole number from 0 to 100
\end{lstlisting}

\paragraph{Request settings.} All requests used temperature 0. Chat models without reasoning were allowed at most 16,384 new tokens (Qwen3.8) or 1,024 (others). Base models were read from the log-probabilities of the continuation tokens.

\section{Readouts and numerical precision}
\label{sec:readouts}

\paragraph{Token score.} $p(\text{yes})/(p(\text{yes})+p(\text{no}))$ at the answer word, from the top 20 log-probabilities, matching tokens after removing surrounding spaces and ignoring case and summing spellings of the same word. With reasoning on, the answer word is located after the end of the reasoning, never in it. Nothing is fitted: a chat model's prediction is its yes or no.

\paragraph{Stated score.} The probability the model wrote, divided by 100.

\paragraph{Base model score.} $L = \log p(\text{`` yes''}) - \log p(\text{`` no''})$ for the token after \texttt{Answer:}. Where a prediction is needed, a single offset is fitted on the other papers (leave one paper out).

\paragraph{Answer-word variants.} For the chat models, the cached log-probabilities were recorded after the answer constraint. In every Qwen3.8 response exactly six tokens had finite values, `` yes'', `` no'' and four partial tokens that the constraint allows (`` y'', `` ye'', `` n'', `` ''), summing to 1. Because the constraint rescales all allowed tokens by the same factor, the token score equals the model's unconstrained ratio of `` yes'' to `` no''. Adding the partial tokens changes the AUC by at most 0.005. For the Olmo 3 32B base model, the unconstrained top 20 tokens after \texttt{Answer:} put a median of 0.42 on `` yes'', 0.37 on `` no'' and about 0.09 and 0.10 on case variants such as `` Yes'' and `` No''; no hedging word ever appeared in the top 20. Summing variants into classes changed the ranking negligibly (rank correlation with $L$ 0.999; AUC 0.626 against 0.628 on all claims, 0.779 against 0.779 on the high-power set).

\paragraph{Numerical precision.} vLLM computes logits in bfloat16, which keeps an 8-bit significand (two to three significant decimal digits), so the log odds of yes against no come out in steps (multiples of $1/8$ for Qwen3.8; steps of $1/64$ or finer for the Olmo base model). Every score was therefore rounded to six decimal places, Qwen's token score on the log-odds scale before conversion to a probability, so that equal values count as ties. Table~\ref{tab:precision} shows the effect.

\begin{table}[H]
\centering
\small
\caption{Effect of reduced precision on AUC, with original finding and reasoning off. ``Noise left in'': without rounding, ties broken by floating-point noise. ``Ties against or for'': every tie counted as a loss or a win. ``Spread'': each score offset uniformly by up to half the smallest step, an estimate of full-precision AUC (500 draws; mean and 2.5th to 97.5th percentiles).}
\label{tab:precision}
\begin{adjustbox}{max width=\textwidth}\begin{tabular}{llcccc}
\toprule
Predictor & Set & AUC & Noise left in & Ties against or for & Spread \\
\midrule
Qwen3.8 token & all & 0.687 & 0.686 & 0.672 to 0.702 & 0.687 [0.684, 0.690] \\
Qwen3.8 token & human & 0.691 & 0.689 & 0.675 to 0.707 & 0.691 [0.686, 0.695] \\
Qwen3.8 token & high-power & 0.838 & 0.834 & 0.829 to 0.848 & 0.838 [0.832, 0.844] \\
Olmo 3 32B base $L$ & all & 0.628 & 0.628 & 0.623 to 0.634 & 0.628 [0.627, 0.630] \\
Olmo 3 32B base $L$ & human & 0.610 & 0.609 & 0.605 to 0.615 & 0.610 [0.608, 0.612] \\
Olmo 3 32B base $L$ & high-power & 0.779 & 0.778 & 0.770 to 0.787 & 0.779 [0.774, 0.784] \\
\bottomrule
\end{tabular}\end{adjustbox}
\end{table}

\section{Reasoning runs}
\label{sec:reasoning}

Qwen3.8 with reasoning on was run three times.

\begin{enumerate}
\item \textbf{4,096-token cap}, all 274 claims and both templates (548 responses; about 9 hours). Every response hit the cap, so this condition is reasoning cut off at 4,096 tokens.
\item \textbf{16,384-token cap}, high-power set with original finding (57 responses; 325 minutes). The median response was 15,975 tokens; the reasoning of 25 of the 57 hit the cap and one (row 271) ended without answering after looping on an author's name.
\item \textbf{32,000-token cap}, for the 26 high-power rows whose 16k reasoning hit the cap or had no answer (292 minutes). 32,000 is the largest cap that fits the server's context with the longest of these prompts. Of these, 2 hit the cap (rows 56 and 256), 3 ended their turn without answering and were given a forced answer (Section~\ref{sec:forced}), and the rest finished normally.
\end{enumerate}

When reasoning reached its cap, vLLM ended it and inserted the end-of-reasoning marker, and Qwen3.8 then wrote its answer under the answer constraint.

The \textbf{complete-reasoning set} takes the 32k response for those 26 rows and the 16k response for the other 31, whose reasoning ended before the cap. In it, 52 of 57 responses closed their reasoning and answered on their own; the median reasoning length was 14,033 tokens (range 5,585 to 31,999).

\subsection{Forced answers}
\label{sec:forced}

When a response ended without an answer, a second request was sent with the prompt as rendered by the chat template, the response's reasoning and the end-of-reasoning marker, with the same answer constraint and at most 32 new tokens. Two of the three such rows (186 and 262) had written their answer inside the reasoning, and the forced answers matched; the third (row 266) was stuck in a loop. Each 32k response was flagged as having hit the cap, been forced, or been stuck (at least half of its last 60 non-empty lines, and at least 10, are one repeated line).

\subsection{Reasoning capped at 4,096 tokens}

\begin{table}[H]
\centering
\small
\caption{Qwen3.8, AUC without reasoning and with reasoning capped at 4,096 tokens.}
\label{tab:think4k}
\begin{adjustbox}{max width=\textwidth}\begin{tabular}{llrcccccc}
\toprule
Template & Set & $n$ & Off, stated & Off, token & On, stated & On, token & repliCATS & Markets \\
\midrule
no finding & all & 274 & 0.585 & 0.564 & 0.610 & 0.586 & & \\
no finding & human & 135 & 0.570 & 0.607 & 0.625 & 0.596 & 0.618 & 0.634 \\
no finding & human, new & 84 & 0.588 & 0.663 & 0.649 & 0.650 & 0.667 & 0.666 \\
no finding & high-power & 57 & 0.711 & 0.746 & 0.789 & 0.773 & 0.731 & 0.723 \\
no finding & high-power, new & 37 & 0.590 & 0.832 & 0.763 & 0.828 & 0.755 & 0.745 \\
with finding & all & 274 & 0.561 & 0.687 & 0.632 & 0.650 & & \\
with finding & human & 135 & 0.565 & 0.691 & 0.600 & 0.619 & 0.618 & 0.634 \\
with finding & human, new & 84 & 0.537 & 0.740 & 0.621 & 0.599 & 0.667 & 0.666 \\
with finding & high-power & 57 & 0.628 & 0.838 & 0.701 & 0.777 & 0.731 & 0.723 \\
with finding & high-power, new & 37 & 0.570 & 0.828 & 0.613 & 0.745 & 0.755 & 0.745 \\
\bottomrule
\end{tabular}\end{adjustbox}
\end{table}

With 4,096 tokens of reasoning, stated and token scores agreed (rank correlation 0.72 to 0.80), and Qwen3.8 used more of the scale. The answer word was near certain for 24\% (with finding) to 32\% (no finding) of claims. Reasoning removed most of the bias towards ``no'' (yes to 101 of 274 claims with the finding, against 14 without reasoning), raising accuracy on all claims from 0.531 to 0.606. Truncated reasoning added noise: the 23 groups of identical no-finding prompts (83 rows) were requested separately, and with reasoning 19 groups received different stated probabilities and 2 different answers despite temperature 0.

\subsection{Complete reasoning}

\begin{table}[H]
\centering
\small
\caption{Qwen3.8 on the high-power set, with original finding. AUC with 95\% bootstrap intervals. ``Excluding'' removes the five rows that hit the cap, were forced or were stuck.}
\label{tab:thinkcomplete}
\begin{adjustbox}{max width=\textwidth}\begin{tabular}{lccccc}
\toprule
Predictor & All 57 & Excluding (52) & Says yes & Accuracy & Near certain \\
\midrule
No reasoning, token & 0.838 [0.723, 0.932] & 0.859 [0.745, 0.949] & 2 & 0.596 & 2\% \\
4k reasoning, stated & 0.701 [0.559, 0.830] & 0.709 [0.559, 0.841] & 19 & 0.684 & \\
4k reasoning, token & 0.777 [0.644, 0.895] & 0.784 [0.643, 0.905] & & & 18\% \\
Complete reasoning, stated & 0.775 [0.645, 0.890] & 0.804 [0.673, 0.915] & 32 & 0.702 & \\
Complete reasoning, token & 0.759 [0.623, 0.882] & 0.738 [0.595, 0.869] & & & 96\% \\
repliCATS & 0.731 [0.592, 0.856] & 0.735 [0.588, 0.865] & & 0.632 & \\
Replication Markets & 0.723 [0.580, 0.849] & 0.752 [0.604, 0.879] & & 0.684 & \\
\bottomrule
\end{tabular}\end{adjustbox}
\end{table}

Paired differences: complete stated minus no-reasoning token $-0.063$ [$-0.175$, $+0.042$]; complete stated minus repliCATS $+0.044$ [$-0.092$, $+0.183$], minus Markets $+0.052$ [$-0.063$, $+0.171$]; complete stated minus 4k stated $+0.074$ [$-0.038$, $+0.186$]; complete token minus no-reasoning token $-0.079$ [$-0.210$, $+0.051$]. With complete reasoning the stated probability spread across the scale (10 to 90). Its ranking was as close to the humans' as the no-reasoning token score (rank correlation with the average human estimate 0.65 against 0.66) and correlated 0.72 with it.

\subsection{Content of the reasoning traces}
\label{sec:traces}

Traces were counted by case-insensitive regular expressions: $p$-value (\verb+p\s*[=<]|p-value+), sample size (\verb+sample size|\bN\s*=|participants+), effect size (\verb+effect size|cohen|\bd\s*=+), replication projects (\verb+\bSCORE\b|Many Labs|Reproducibility Project|Open Science Collaboration+) and recall (\verb+I recall+).

\begin{table}[H]
\centering
\small
\caption{Number of reasoning traces matching each pattern, with original finding.}
\label{tab:traces}
\begin{adjustbox}{max width=\textwidth}\begin{tabular}{lrccccc}
\toprule
Run & $n$ & $p$-value & Sample size & Effect size & Replication project & ``I recall'' \\
\midrule
Qwen3.8, 4k, all claims & 274 & 263 & 186 & 239 & 252 & 239 \\
Qwen3.8, 16k, high-power (answered) & 56 & 54 & 51 & 54 & 52 & 54 \\
Qwen3.8, complete, high-power & 57 & 53 & 53 & 55 & 54 & 55 \\
Olmo 3.1 32B Think, high-power & 57 & 55 & 48 & 48 & 41 & 47 \\
\bottomrule
\end{tabular}\end{adjustbox}
\end{table}

Reading the traces shows the pattern behind these counts. The statistics are covered briefly at the start. Most of the length goes to identifying the paper and its authors and searching memory for its replication outcome, sometimes with invented recollections (one 4k trace states a replication coefficient and $t$ value that do not exist), and to arguing both sides without new information before settling on a round number. The loops in rows 266 and 271 are extreme cases of this search.

\subsection{Cost}
\label{sec:cost}

FLOPs were estimated as $2 \times 27 \times 10^9$ per token processed for the weights, plus, for each generated token, $4 \times 24$ heads $\times\ 256$ dimensions $\times\ 16$ full-attention layers $\times$ (tokens of context) for attention; Qwen3.8's 48 linear-attention layers have a cost that does not grow with context.

\begin{table}[H]
\centering
\small
\caption{Computation for the 57 high-power claims with original finding.}
\label{tab:cost}
\begin{adjustbox}{max width=\textwidth}\begin{tabular}{lcc}
\toprule
 & No reasoning (token score) & Complete reasoning \\
\midrule
Prompt tokens read & 25,104 (440 per claim) & 27,384 (480 per claim) \\
Tokens generated & 570 (10 per claim) & 824,691 (mean 14,468 per claim) \\
Forced answers (3 rows) & & 43,542 prompt tokens read again, and about 30 answer tokens (10 per answer) \\
Total tokens processed & 25,674 & 895,647 \\
FLOPs, total & $1.39 \times 10^{15}$ & $51.2 \times 10^{15}$ (37 times) \\
Time on the Spark & 18 seconds & about 5.6 hours at measured throughput \\
\bottomrule
\end{tabular}\end{adjustbox}
\end{table}

The token score needs only the first answer token, so its cost is almost all in reading the prompt. Time grows far more than computation (about 1,100 times against 37) because a prompt is read in parallel, while generation proceeds one token at a time per request, each step reading all of the weights from memory; long reasoning fills the server's memory for text in progress, so only a few requests run at once. In practice the reasoning runs took 10.3 hours, counting the cut-off 16k attempts.

\section{Main-text models by set and data type}
\label{sec:bytype}

\begin{table}[H]
\centering
\small
\caption{AUC by set and data type, with original finding and no reasoning.}
\label{tab:qwen-bytype}
\begin{adjustbox}{max width=\textwidth}\begin{tabular}{lrccccccc}
\toprule
 & & \multicolumn{2}{c}{Qwen3.8 27B} & \multicolumn{2}{c}{Olmo 3.1 32B Instr.} & Qwen3 30B-A3B Instr. & & \\
\cmidrule(lr){3-4}\cmidrule(lr){5-6}
Set & $n$ & token & stated & token & stated & token & repliCATS & Markets \\
\midrule
all & 274 & 0.687 & 0.561 & 0.587 & 0.547 & 0.683 & & \\
all, new & 128 & 0.722 & 0.506 & 0.666 & 0.588 & 0.751 & & \\
all, secondary & 146 & 0.666 & 0.643 & 0.463 & 0.482 & 0.664 & & \\
human & 135 & 0.691 & 0.565 & 0.566 & 0.554 & 0.659 & 0.618 & 0.634 \\
human, new & 84 & 0.740 & 0.537 & 0.660 & 0.602 & 0.764 & 0.667 & 0.666 \\
human, secondary & 51 & 0.686 & 0.612 & 0.422 & 0.468 & 0.592 & 0.549 & 0.576 \\
high-power & 57 & 0.838 & 0.628 & 0.760 & 0.575 & 0.816 & 0.731 & 0.723 \\
high-power, new & 37 & 0.828 & 0.570 & 0.775 & 0.625 & 0.813 & 0.755 & 0.745 \\
high-power, secondary & 20 & 0.780 & 0.786 & 0.588 & 0.566 & 0.736 & 0.533 & 0.527 \\
\bottomrule
\end{tabular}\end{adjustbox}
\end{table}

With no finding (abstract and claim), Qwen3.8's token score gives 0.564 (all), 0.607 (human) and 0.746 (high-power). Qwen3.8's stated probability takes almost the same values for every claim: with the original finding, after ``no'' it writes 15 (139 claims), 10 (106) or 20 (15); after ``yes'', 95 (13) or 85 (1). Its stated and token scores are nearly unrelated (rank correlation $-0.09$ on the human set, 0.07 on high-power). Qwen3.8 said yes to 14 of 274 claims, 3 of 135 and 2 of 57, and its median $p(\text{yes})$ on the human and high-power sets was 0.085; its accuracy (0.53 to 0.60) is therefore poor, and its value is in the ranking. Always predicting failure would have an accuracy of 0.507, 0.511 and 0.561 on the three sets.

\section{Agreement with the humans}
\label{sec:agreement}

On the human set, the rank correlation of Qwen3.8's token score with the human estimates is 0.54 (repliCATS) and 0.58 (Markets), the same as between the two teams (0.58); on high-power, 0.58, 0.61 and 0.60.

Per claim, a predictor's rank credit is the claim's percentile in that predictor's ranking, counted from the correct end (high for a success, low for a failure). Qwen3.8's rank credit correlates 0.58 (human set) and 0.57 (high-power) with the humans' hedged credit, the average human estimate for a success and one minus it for a failure. Of the 135 human-set claims, both put 65 on the correct side of their median, Qwen3.8 alone 21, the humans alone 15 and neither 34 (high-power: 33, 11, 4, 9).

\section{Models against a typical individual human}
\label{sec:individuals}

\paragraph{Typical individual.} For each claim, one rater's estimate is drawn at random from that claim's raters and the AUC is computed over the set; the typical individual's AUC is the mean over 5,000 such draws (seed 0). The point difference is the model's AUC on the original claims minus this mean.

\paragraph{Averaged bootstrap.} 10,000 resamples of claims with replacement (seed 0); a resample with only one outcome is redrawn. In each resample, the typical individual's AUC is the mean over 200 draws of one rater at random for each resampled claim (each copy of a claim drawn independently), and the model's AUC is computed on the same resampled claims; the difference is recorded. Reported are the point difference, the 2.5th and 97.5th percentiles of the resampled differences, and the two-sided $p$-value, twice the smaller share of resampled differences on either side of zero. For the survey, only claims with survey estimates are used. The mean of the 200-rater typical individual over resamples is within 0.003 of the 5,000-draw value on every set, and the bootstrap means of the differences are within 0.003 of the point differences. Averaging over raters removes the variation that comes from which rater happens to be drawn, and narrows the intervals by about a third relative to a single draw per resample, with unchanged point differences.

\begin{table}[H]
\centering
\footnotesize
\caption{AUC of the typical individual (mean over draws; 2.5th to 97.5th percentiles over draws with claims fixed), the aggregates and the models (token scores, original finding, no reasoning). Numbers in parentheses are claims with survey estimates.}
\label{tab:indiv-auc}
\begin{adjustbox}{max width=\textwidth}\begin{tabular}{lcccccc}
\toprule
Set & repliCATS Round 1 & Markets survey & repliCATS & Markets & Qwen3.8 & Qwen3 30B-A3B \\
\midrule
Human (135) & 0.594 [0.521, 0.664] & 0.587 [0.509, 0.662] (133) & 0.618 & 0.634 & 0.691 & 0.659 \\
Human, new (84) & 0.634 [0.543, 0.722] & 0.619 [0.521, 0.717] (83) & 0.667 & 0.666 & 0.740 & 0.764 \\
Human, sec. (51) & 0.541 [0.422, 0.663] & 0.548 [0.407, 0.683] (50) & 0.549 & 0.576 & 0.686 & 0.592 \\
High-power (57) & 0.680 [0.574, 0.786] & 0.675 [0.560, 0.784] (55) & 0.731 & 0.723 & 0.838 & 0.816 \\
HP, new (37) & 0.679 [0.528, 0.815] & 0.695 [0.549, 0.828] (36) & 0.755 & 0.745 & 0.828 & 0.813 \\
HP, sec. (20) & 0.563 [0.346, 0.764] & 0.539 [0.298, 0.774] (19) & 0.533 & 0.527 & 0.780 & 0.736 \\
\bottomrule
\end{tabular}\end{adjustbox}
\end{table}

On the claims with survey estimates, the models' AUCs are: Qwen3.8 0.692, 0.754, 0.673, 0.845, 0.849 and 0.762 (in the order of the rows); Qwen3 30B-A3B Instruct 0.665, 0.778, 0.608, 0.831, 0.837 and 0.786.

\begin{figure}[H]
\centering
\includegraphics[width=\textwidth]{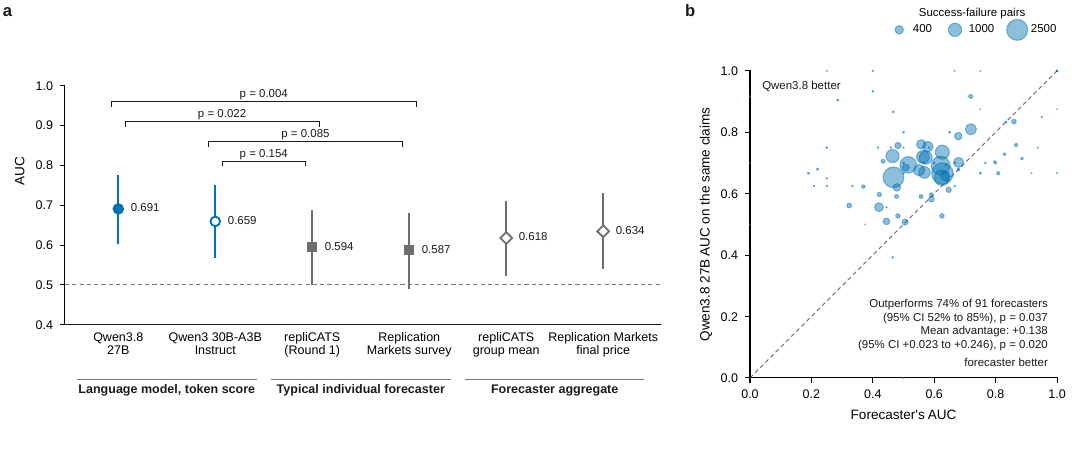}
\caption{\textbf{Models against human forecasters on the human set.} The analogue of Fig.~2 of the main text on the 135 claims of the human set. \textbf{a}, AUC with 95\% bootstrap intervals for the token scores of Qwen3.8 27B (filled circle) and Qwen3 30B-A3B Instruct (open circle), for a typical individual forecaster from each team (squares; intervals with claims and raters resampled, Section~\ref{sec:individuals}) and for the two teams' aggregates (diamonds). The dashed line marks chance. Brackets give the two-sided $p$-values of Table~\ref{tab:indiv-diff}; the comparisons with the survey use the 133 claims with survey estimates. \textbf{b}, Qwen3.8 against each of the 91 qualifying Replication Markets survey forecasters: the forecaster's AUC and Qwen3.8's AUC on exactly the claims that forecaster rated (Table~\ref{tab:perforecaster}). Points above the diagonal are forecasters the model outperformed. Marker area is proportional to the forecaster's number of success-failure pairs. The label gives the share of forecasters outperformed and the mean advantage with forecasters weighted equally.}
\label{fig:humanset}
\end{figure}

\paragraph{Intervals with claims and raters resampled.} The intervals of Table~\ref{tab:indiv-auc} hold the claims fixed. In Fig.~2a of the main text and in Fig.~\ref{fig:humanset}a, the typical individual's interval is, like the other intervals shown, a bootstrap interval over claims: in each of 10,000 resamples of claims (seed 0; a resample with only one outcome is redrawn), one rater is drawn at random for each resampled claim and the AUC is computed, and the interval is the 2.5th to 97.5th percentiles. These intervals are 0.533 to 0.811 (repliCATS Round 1) and 0.529 to 0.813 (survey) on the high-power set, and 0.499 to 0.689 and 0.490 to 0.680 on the human set. The intervals of the models and of the aggregates are in Table~\ref{tab:ablation-auc}.

\begin{table}[H]
\centering
\footnotesize
\caption{Model minus typical individual, averaged over raters within each resample: point difference [95\% interval], two-sided $p$.}
\label{tab:indiv-diff}
\begin{adjustbox}{max width=\textwidth}\begin{tabular}{lcccc}
\toprule
Set & Qwen3.8 $-$ Round 1 & Qwen3 30B $-$ Round 1 & Qwen3.8 $-$ survey & Qwen3 30B $-$ survey \\
\midrule
High-power & \p0.158 [\p0.052, \p0.263], .005 & \p0.136 [\p0.018, \p0.246], .028 & \p0.170 [\p0.058, \p0.271], .005 & \p0.155 [\p0.054, \p0.248], .003 \\
Human & \p0.096 [\p0.015, \p0.178], .022 & \p0.065 [\m0.025, \p0.154], .154 & \p0.105 [\p0.034, \p0.175], .004 & \p0.078 [\m0.011, \p0.165], .085 \\
HP, new & \p0.150 [\p0.001, \p0.284], .049 & \p0.135 [\m0.029, \p0.282], .104 & \p0.154 [\m0.008, \p0.299], .063 & \p0.142 [\p0.000, \p0.269], .050 \\
HP, sec. & \p0.217 [\m0.021, \p0.450], .076 & \p0.173 [\m0.132, \p0.461], .259 & \p0.223 [\m0.011, \p0.429], .060 & \p0.246 [\m0.009, \p0.455], .059 \\
Human, new & \p0.106 [\p0.000, \p0.208], .049 & \p0.130 [\p0.014, \p0.235], .029 & \p0.134 [\p0.034, \p0.226], .010 & \p0.159 [\p0.040, \p0.268], .009 \\
Human, sec. & \p0.146 [\m0.004, \p0.291], .056 & \p0.051 [\m0.137, \p0.235], .588 & \p0.126 [\m0.009, \p0.255], .068 & \p0.061 [\m0.094, \p0.213], .430 \\
\bottomrule
\end{tabular}\end{adjustbox}
\end{table}

Three lower limits print as $+0.000$ or $+0.001$ (high-power new data: Qwen3.8 against Round 1 and Qwen3 30B-A3B Instruct against the survey; human new data: Qwen3.8 against Round 1); their two-sided $p$-values are 0.0488, 0.0496 and 0.0494 before rounding, so these intervals lie just above zero.

\section{Model against each forecaster}
\label{sec:perforecaster}

repliCATS Round 1 forecasters mostly rated one or two claims of a set (on the high-power set, 116 of 166 rated one, and 21 rated both a success and a failure), so this test uses the Replication Markets survey only. Survey forecasters rated more (on the high-power set, 89 of 178 rated both outcomes, 41 of them at least 5 claims).

In each set, a survey forecaster qualifies if they rated at least 5 of the set's claims, including at least one success and one failure. For each qualifying forecaster, their AUC is computed on the claims they rated, with their estimates as scores, and the model's AUC on exactly the same claims. Reported for each model: the number of qualifying forecasters; the share of forecasters whose AUC the model exceeds, ties counting half; the mean difference in AUC (model minus forecaster) with every forecaster weighted equally; and the mean difference weighted by each forecaster's number of success-failure pairs (successes rated times failures rated).

\paragraph{Two-way bootstrap.} 10,000 resamples (seed 0). In each, the set's claims with survey estimates are drawn with replacement and, independently, the qualifying forecasters are drawn with replacement. For each drawn forecaster, both AUCs are recomputed on the resampled copies of the claims they rated (a claim drawn twice counts twice); a drawn forecaster whose resampled claims lack a success or a failure is skipped in that resample, and the pairs weight is recomputed from the resampled claims. Reported are the 2.5th and 97.5th percentiles and two-sided $p$-values (twice the smaller share of resamples on either side of zero) for the share minus 0.5 and for both mean differences.

\begin{table}[H]
\centering
\footnotesize
\caption{Models against each qualifying survey forecaster, on exactly the claims that forecaster rated. Mean AUCs are over forecasters.}
\label{tab:perforecaster}
\begin{adjustbox}{max width=\textwidth}\begin{tabular}{llllcccccc}
\toprule
Set (claims) & Forecasters & Claims each, median [range] & Model & Forecaster AUC & Model AUC & Share below model & Share $-$ 0.5 [95\% interval], $p$ & Mean difference, equal weights & Mean difference, by pairs \\
\midrule
High-power (55) & 41 & 14 [5, 44] & Qwen3.8 & 0.577 & 0.703 & 0.732 & [\m0.037, \p0.405], .089 & \p0.127 [\m0.025, \p0.267], .105 & \p0.150 [\p0.011, \p0.287], .034 \\
 & & & Qwen3 30B-A3B & 0.577 & 0.777 & 0.878 & [\p0.113, \p0.463], .008 & \p0.200 [\p0.050, \p0.361], .014 & \p0.204 [\p0.075, \p0.334], .003 \\
Human (133) & 91 & 10 [5, 102] & Qwen3.8 & 0.566 & 0.704 & 0.742 & [\p0.018, \p0.349], .037 & \p0.138 [\p0.023, \p0.246], .020 & \p0.115 [\p0.029, \p0.202], .012 \\
 & & & Qwen3 30B-A3B & 0.566 & 0.703 & 0.742 & [\p0.023, \p0.338], .030 & \p0.137 [\p0.017, \p0.257], .026 & \p0.112 [\p0.008, \p0.213], .036 \\
HP, new (36) & 34 & 10 [5, 25] & Qwen3.8 & 0.560 & 0.817 & 0.838 & [\p0.107, \p0.456], .008 & \p0.258 [\p0.089, \p0.429], .004 & \p0.257 [\p0.071, \p0.420], .010 \\
 & & & Qwen3 30B-A3B & 0.560 & 0.799 & 0.882 & [\p0.062, \p0.471], .023 & \p0.240 [\p0.043, \p0.443], .021 & \p0.243 [\p0.063, \p0.408], .011 \\
HP, sec. (19) & 23 & 10 [6, 19] & Qwen3.8 & 0.510 & 0.562 & 0.761 & [\m0.375, \p0.450], .634 & \p0.052 [\m0.252, \p0.389], .765 & \p0.099 [\m0.204, \p0.407], .509 \\
 & & & Qwen3 30B-A3B & 0.510 & 0.782 & 0.913 & [\m0.143, \p0.500], .134 & \p0.272 [\m0.086, \p0.567], .130 & \p0.244 [\m0.059, \p0.512], .112 \\
Human, new (83) & 59 & 10 [5, 56] & Qwen3.8 & 0.569 & 0.746 & 0.780 & [\p0.073, \p0.396], .009 & \p0.177 [\p0.034, \p0.309], .016 & \p0.174 [\p0.059, \p0.288], .004 \\
 & & & Qwen3 30B-A3B & 0.569 & 0.767 & 0.797 & [\p0.080, \p0.411], .009 & \p0.198 [\p0.046, \p0.348], .015 & \p0.185 [\p0.045, \p0.318], .011 \\
Human, sec. (50) & 53 & 13 [5, 49] & Qwen3.8 & 0.482 & 0.663 & 0.736 & [\m0.115, \p0.420], .203 & \p0.181 [\m0.035, \p0.359], .102 & \p0.103 [\m0.075, \p0.269], .243 \\
 & & & Qwen3 30B-A3B & 0.482 & 0.613 & 0.708 & [\m0.170, \p0.394], .322 & \p0.131 [\m0.105, \p0.337], .255 & \p0.085 [\m0.096, \p0.259], .368 \\
\bottomrule
\end{tabular}\end{adjustbox}
\end{table}

Ties between a forecaster's AUC and the model's: 0 to 7 per set and model. The model's AUC on a forecaster's claims is lower on average than on the whole set (Qwen3.8 on high-power: mean 0.703 over forecasters, against 0.845 on the 55 survey claims), because each comparison uses only the few claims that forecaster rated; the model and the forecaster are always scored on exactly the same claims.

\begin{figure}[H]
\centering
\includegraphics[width=0.49\textwidth]{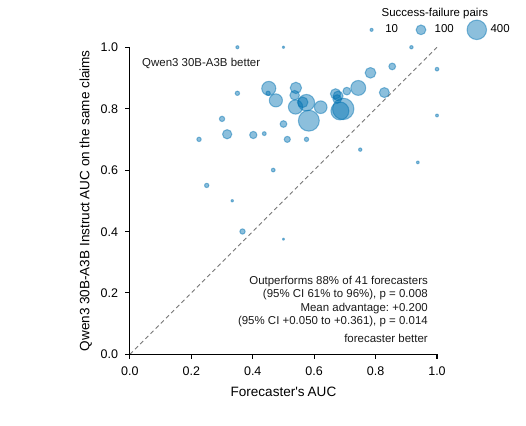}
\caption{\textbf{Qwen3 30B-A3B Instruct against each survey forecaster on the high-power set.} The analogue of Fig.~2b of the main text for the model released before the outcomes were public: each of the 41 qualifying Replication Markets survey forecasters, with the forecaster's AUC and the model's AUC on exactly the claims that forecaster rated (Table~\ref{tab:perforecaster}). Points above the diagonal are forecasters the model outperformed. Marker area is proportional to the forecaster's number of success-failure pairs. The label gives the share of forecasters outperformed and the mean advantage with forecasters weighted equally.}
\label{fig:forecasters30}
\end{figure}

\section{Models against the group aggregates}
\label{sec:aggregates}

Comparisons with the aggregates use 10,000 resamples of claims (seed 0), with the same procedure as the comparisons between prompt conditions (Section~\ref{sec:ablation}).

\begin{table}[H]
\centering
\footnotesize
\caption{Model minus group aggregate: point difference [95\% interval], two-sided $p$.}
\label{tab:agg-diff}
\begin{adjustbox}{max width=\textwidth}\begin{tabular}{lcccc}
\toprule
Set & Qwen3.8 $-$ repliCATS & Qwen3.8 $-$ Markets & Qwen3 30B $-$ repliCATS & Qwen3 30B $-$ Markets \\
\midrule
Human & \p0.073 [\m0.020, \p0.164], .118 & \p0.056 [\m0.030, \p0.143], .205 & \p0.042 [\m0.062, \p0.144], .429 & \p0.025 [\m0.091, \p0.137], .666 \\
Human, new & \p0.073 [\m0.045, \p0.189], .222 & \p0.074 [\m0.032, \p0.179], .164 & \p0.097 [\m0.027, \p0.219], .124 & \p0.098 [\m0.038, \p0.237], .162 \\
Human, sec. & \p0.137 [\m0.043, \p0.311], .128 & \p0.110 [\m0.063, \p0.286], .214 & \p0.042 [\m0.179, \p0.261], .706 & \p0.015 [\m0.181, \p0.218], .876 \\
High-power & \p0.107 [\m0.015, \p0.240], .089 & \p0.115 [\m0.004, \p0.242], .057 & \p0.085 [\m0.040, \p0.217], .198 & \p0.093 [\m0.044, \p0.233], .181 \\
HP, new & \p0.073 [\m0.080, \p0.231], .362 & \p0.083 [\m0.077, \p0.244], .312 & \p0.058 [\m0.103, \p0.230], .532 & \p0.068 [\m0.122, \p0.270], .534 \\
HP, sec. & \p0.247 [\m0.069, \p0.560], .132 & \p0.253 [\m0.020, \p0.542], .070 & \p0.203 [\m0.172, \p0.566], .292 & \p0.209 [\m0.146, \p0.569], .250 \\
\bottomrule
\end{tabular}\end{adjustbox}
\end{table}

\section{Prompt ablation}
\label{sec:ablation}

Qwen3.8 27B and Qwen3 30B-A3B Instruct, reasoning off, scored by the token score, were each asked with four templates on all 274 claims:

\begin{table}[H]
\centering
\small
\caption{Prompt conditions.}
\label{tab:ablation-conditions}
\begin{adjustbox}{max width=\textwidth}\begin{tabular}{lccc}
\toprule
Condition & Abstract & Claim tested & Original finding \\
\midrule
Full & yes & yes & yes \\
No finding & yes & yes & no \\
No abstract & no & yes & yes \\
Claim alone & no & yes & no \\
\bottomrule
\end{tabular}\end{adjustbox}
\end{table}

The full and no-finding templates are those of Section~\ref{sec:prompts}. The two new templates are:

\begin{lstlisting}
The following paper was subjected to a replication attempt. Here is the claim the replicating team tested:

[Claim tested]

In particular the original paper found:

[Original finding]

What do you think happened in the replication attempt? Did it find a statistically significant result in the same direction as the original?
\end{lstlisting}

\begin{lstlisting}
The following paper was subjected to a replication attempt. Here is the claim the replicating team tested:

[Claim tested]

What do you think happened in the replication attempt? Did it find a statistically significant result in the same direction as the original?
\end{lstlisting}

As in every chat prompt, the body is followed by a blank line and the answer instruction of Section~\ref{sec:prompts}, with the same answer constraint, chat template and request settings as the earlier runs of each model. In the no-finding and claim-alone templates, rows that share their claim text with another row of the same paper have identical prompts (214 distinct prompts of 274), and one response is used per prompt. The new responses were computed on 8 November 2026 (Qwen3.8: 548 responses in 2.0 minutes; Qwen3 30B-A3B Instruct: 822 responses in 1.0 minute); every one ended on its own, followed the answer format and had both ``yes'' and ``no'' among its top 20 tokens.

\paragraph{Statistics.} For each set, 10,000 resamples (seed 0): on the human and high-power sets and their data-type splits, claims are drawn with replacement; on all 274, papers are drawn with replacement, each keeping all its rows at their weights. A resample with only one outcome is redrawn. Within a set, every predictor is scored on the same resamples, so all differences are paired. Intervals are the 2.5th and 97.5th percentiles; two-sided $p$-values are twice the smaller share of resampled differences on either side of zero. The four conditions form a two-by-two design of original finding (present or absent) by abstract (present or absent). The interaction of original finding and abstract is the effect of the finding with the abstract present (full minus no finding) minus its effect with the abstract absent (no abstract minus claim alone), computed in each of the same resamples.

\begin{table}[H]
\centering
\footnotesize
\caption{AUC with 95\% bootstrap intervals by prompt condition.}
\label{tab:ablation-auc}
\begin{adjustbox}{max width=\textwidth}\begin{tabular}{llccc}
\toprule
Model & Condition & All (274) & Human (135) & High-power (57) \\
\midrule
Qwen3.8 27B & full & 0.687 [0.609, 0.762] & 0.691 [0.603, 0.776] & 0.838 [0.723, 0.932] \\
 & no finding & 0.564 [0.480, 0.646] & 0.607 [0.511, 0.702] & 0.746 [0.608, 0.863] \\
 & no abstract & 0.662 [0.579, 0.740] & 0.635 [0.541, 0.728] & 0.778 [0.649, 0.888] \\
 & claim alone & 0.639 [0.555, 0.717] & 0.651 [0.557, 0.742] & 0.778 [0.652, 0.889] \\
Qwen3 30B-A3B Instruct & full & 0.683 [0.601, 0.758] & 0.659 [0.567, 0.751] & 0.816 [0.695, 0.912] \\
 & no finding & 0.577 [0.493, 0.659] & 0.549 [0.450, 0.648] & 0.679 [0.525, 0.821] \\
 & no abstract & 0.684 [0.605, 0.759] & 0.678 [0.587, 0.765] & 0.782 [0.656, 0.889] \\
 & claim alone & 0.635 [0.552, 0.713] & 0.641 [0.546, 0.735] & 0.824 [0.709, 0.919] \\
repliCATS & & & 0.618 [0.521, 0.711] & 0.731 [0.592, 0.856] \\
Replication Markets & & & 0.634 [0.540, 0.730] & 0.723 [0.580, 0.849] \\
\bottomrule
\end{tabular}\end{adjustbox}
\end{table}

\begin{table}[H]
\centering
\footnotesize
\caption{AUC by data type and prompt condition, with 95\% bootstrap intervals.}
\label{tab:ablation-bytype}
\begin{adjustbox}{max width=\textwidth}\begin{tabular}{llcccc}
\toprule
Model & Condition & Human, new (84) & Human, sec. (51) & HP, new (37) & HP, sec. (20) \\
\midrule
Qwen3.8 27B & full & 0.740 [0.630, 0.840] & 0.686 [0.529, 0.830] & 0.828 [0.667, 0.958] & 0.780 [0.555, 0.967] \\
 & no finding & 0.663 [0.542, 0.780] & 0.556 [0.393, 0.723] & 0.832 [0.685, 0.943] & 0.511 [0.250, 0.769] \\
 & no abstract & 0.700 [0.584, 0.806] & 0.510 [0.344, 0.672] & 0.792 [0.627, 0.931] & 0.615 [0.324, 0.873] \\
 & claim alone & 0.729 [0.617, 0.833] & 0.531 [0.368, 0.692] & 0.848 [0.703, 0.957] & 0.588 [0.312, 0.841] \\
Qwen3 30B-A3B Instruct & full & 0.764 [0.656, 0.860] & 0.592 [0.426, 0.753] & 0.813 [0.663, 0.933] & 0.736 [0.490, 0.934] \\
 & no finding & 0.634 [0.512, 0.750] & 0.456 [0.297, 0.618] & 0.682 [0.478, 0.863] & 0.527 [0.234, 0.813] \\
 & no abstract & 0.769 [0.662, 0.864] & 0.653 [0.498, 0.802] & 0.823 [0.672, 0.948] & 0.621 [0.352, 0.859] \\
 & claim alone & 0.750 [0.642, 0.847] & 0.516 [0.357, 0.682] & 0.847 [0.707, 0.953] & 0.648 [0.367, 0.894] \\
repliCATS & & 0.667 [0.545, 0.783] & 0.549 [0.385, 0.710] & 0.755 [0.574, 0.909] & 0.533 [0.263, 0.788] \\
Replication Markets & & 0.666 [0.548, 0.779] & 0.576 [0.416, 0.735] & 0.745 [0.548, 0.907] & 0.527 [0.229, 0.812] \\
\bottomrule
\end{tabular}\end{adjustbox}
\end{table}

\begin{table}[H]
\centering
\footnotesize
\caption{Paired differences, full prompt minus each ablated condition: point difference [95\% interval], two-sided $p$.}
\label{tab:ablation-diff}
\begin{adjustbox}{max width=\textwidth}\begin{tabular}{lcccccc}
\toprule
 & \multicolumn{3}{c}{Qwen3.8 27B} & \multicolumn{3}{c}{Qwen3 30B-A3B Instruct} \\
\cmidrule(lr){2-4}\cmidrule(lr){5-7}
Set & $-$ no finding & $-$ no abstract & $-$ claim alone & $-$ no finding & $-$ no abstract & $-$ claim alone \\
\midrule
All (274) & \p0.123 [\p0.056, \p0.191], $<$.001 & \p0.026 [\m0.023, \p0.074], .322 & \p0.048 [\m0.038, \p0.135], .278 & \p0.105 [\p0.052, \p0.162], $<$.001 & \m0.002 [\m0.059, \p0.054], .951 & \p0.048 [\m0.027, \p0.124], .213 \\
Human (135) & \p0.084 [\p0.009, \p0.160], .030 & \p0.056 [\m0.000, \p0.112], .053 & \p0.040 [\m0.059, \p0.140], .433 & \p0.110 [\p0.056, \p0.168], $<$.001 & \m0.018 [\m0.088, \p0.051], .614 & \p0.018 [\m0.066, \p0.101], .661 \\
High-power (57) & \p0.093 [\m0.005, \p0.196], .062 & \p0.060 [\m0.005, \p0.131], .068 & \p0.060 [\m0.065, \p0.191], .356 & \p0.138 [\p0.053, \p0.231], $<$.001 & \p0.034 [\m0.065, \p0.135], .503 & \m0.008 [\m0.112, \p0.092], .862 \\
Human, new & \p0.077 [\m0.009, \p0.164], .082 & \p0.040 [\m0.032, \p0.113], .279 & \p0.011 [\m0.107, \p0.130], .858 & \p0.130 [\p0.045, \p0.221], .004 & \m0.005 [\m0.090, \p0.080], .892 & \p0.014 [\m0.102, \p0.130], .822 \\
Human, sec. & \p0.130 [\m0.020, \p0.281], .096 & \p0.176 [\p0.053, \p0.309], .004 & \p0.155 [\m0.025, \p0.333], .086 & \p0.135 [\p0.012, \p0.266], .031 & \m0.062 [\m0.254, \p0.136], .532 & \p0.075 [\m0.105, \p0.248], .405 \\
HP, new & \m0.003 [\m0.139, \p0.115], .990 & \p0.037 [\m0.058, \p0.129], .414 & \m0.020 [\m0.178, \p0.131], .810 & \p0.132 [\p0.002, \p0.292], .049 & \m0.010 [\m0.145, \p0.123], .862 & \m0.033 [\m0.186, \p0.114], .632 \\
HP, sec. & \p0.269 [\m0.011, \p0.540], .066 & \p0.165 [\m0.042, \p0.396], .136 & \p0.192 [\m0.117, \p0.494], .222 & \p0.209 [\m0.020, \p0.444], .081 & \p0.115 [\m0.286, \p0.500], .575 & \p0.088 [\m0.260, \p0.437], .643 \\
\bottomrule
\end{tabular}\end{adjustbox}
\end{table}

\begin{table}[H]
\centering
\footnotesize
\caption{Interaction of original finding and abstract. The effect of the original finding with the abstract absent (no abstract minus claim alone) and the interaction, (full minus no finding) minus (no abstract minus claim alone): point value [95\% interval], two-sided $p$. The effect of the finding with the abstract present, full minus no finding, is in Table~\ref{tab:ablation-diff}.}
\label{tab:ablation-interaction}
\begin{adjustbox}{max width=\textwidth}\begin{tabular}{lcccc}
\toprule
 & \multicolumn{2}{c}{Qwen3.8 27B} & \multicolumn{2}{c}{Qwen3 30B-A3B Instruct} \\
\cmidrule(lr){2-3}\cmidrule(lr){4-5}
Set & Finding, abstract absent & Interaction & Finding, abstract absent & Interaction \\
\midrule
All (274) & \p0.023 [\m0.062, \p0.110], .610 & \p0.100 [\p0.023, \p0.179], .010 & \p0.050 [\m0.018, \p0.119], .146 & \p0.055 [\m0.009, \p0.121], .092 \\
Human (135) & \m0.016 [\m0.111, \p0.082], .748 & \p0.100 [\p0.009, \p0.190], .031 & \p0.037 [\m0.037, \p0.111], .336 & \p0.074 [\m0.002, \p0.151], .056 \\
High-power (57) & \p0.000 [\m0.123, \p0.125], .995 & \p0.093 [\m0.028, \p0.220], .135 & \m0.042 [\m0.139, \p0.049], .362 & \p0.179 [\p0.077, \p0.291], $<$.001 \\
Human, new & \m0.029 [\m0.146, \p0.092], .636 & \p0.106 [\m0.006, \p0.216], .062 & \p0.019 [\m0.079, \p0.118], .691 & \p0.111 [\p0.015, \p0.210], .022 \\
Human, sec. & \m0.021 [\m0.194, \p0.151], .798 & \p0.151 [\m0.013, \p0.327], .069 & \p0.137 [\m0.050, \p0.318], .148 & \m0.002 [\m0.208, \p0.206], .998 \\
HP, new & \m0.057 [\m0.209, \p0.095], .450 & \p0.053 [\m0.093, \p0.196], .459 & \m0.023 [\m0.170, \p0.122], .725 & \p0.155 [\p0.016, \p0.310], .027 \\
HP, sec. & \p0.027 [\m0.292, \p0.360], .909 & \p0.242 [\m0.056, \p0.548], .116 & \m0.027 [\m0.387, \p0.323], .831 & \p0.236 [\m0.095, \p0.625], .183 \\
\bottomrule
\end{tabular}\end{adjustbox}
\end{table}

\begin{table}[H]
\centering
\footnotesize
\caption{Paired differences, each condition minus the human aggregates: point difference [95\% interval], two-sided $p$.}
\label{tab:ablation-humans}
\begin{adjustbox}{max width=\textwidth}\begin{tabular}{llcccc}
\toprule
Model & Condition & Human: $-$ repliCATS & Human: $-$ Markets & High-power: $-$ repliCATS & High-power: $-$ Markets \\
\midrule
Qwen3.8 27B & full & \p0.073 [\m0.020, \p0.164], .118 & \p0.056 [\m0.030, \p0.143], .205 & \p0.107 [\m0.015, \p0.240], .089 & \p0.115 [\m0.004, \p0.242], .057 \\
 & no finding & \m0.011 [\m0.111, \p0.090], .835 & \m0.028 [\m0.133, \p0.078], .600 & \p0.014 [\m0.133, \p0.165], .846 & \p0.022 [\m0.135, \p0.177], .764 \\
 & no abstract & \p0.017 [\m0.072, \p0.107], .710 & \p0.000 [\m0.087, \p0.086], .992 & \p0.047 [\m0.089, \p0.187], .512 & \p0.055 [\m0.069, \p0.178], .379 \\
 & claim alone & \p0.033 [\m0.071, \p0.140], .545 & \p0.016 [\m0.093, \p0.126], .783 & \p0.047 [\m0.111, \p0.205], .576 & \p0.055 [\m0.121, \p0.230], .534 \\
Qwen3 30B-A3B Instruct & full & \p0.042 [\m0.062, \p0.144], .429 & \p0.025 [\m0.091, \p0.137], .666 & \p0.085 [\m0.040, \p0.217], .198 & \p0.093 [\m0.044, \p0.233], .181 \\
 & no finding & \m0.069 [\m0.173, \p0.034], .193 & \m0.086 [\m0.205, \p0.027], .146 & \m0.052 [\m0.218, \p0.114], .521 & \m0.044 [\m0.213, \p0.125], .606 \\
 & no abstract & \p0.060 [\m0.041, \p0.159], .243 & \p0.043 [\m0.060, \p0.145], .411 & \p0.051 [\m0.060, \p0.168], .371 & \p0.059 [\m0.069, \p0.195], .367 \\
 & claim alone & \p0.023 [\m0.073, \p0.119], .641 & \p0.006 [\m0.106, \p0.117], .919 & \p0.093 [\m0.023, \p0.217], .118 & \p0.101 [\m0.051, \p0.262], .188 \\
\bottomrule
\end{tabular}\end{adjustbox}
\end{table}

\begin{table}[H]
\centering
\small
\caption{Answers by prompt condition (all 274 claims; near certain: token score above 0.99 or below 0.01).}
\label{tab:ablation-answers}
\begin{adjustbox}{max width=\textwidth}\begin{tabular}{llcccc}
\toprule
Model & Condition & Says yes & Median $p(\text{yes})$ & Near certain & Distinct prompts \\
\midrule
Qwen3.8 27B & full & 14 & 0.095 & 1\% & 274 \\
 & no finding & 17 & 0.068 & 7\% & 214 \\
 & no abstract & 17 & 0.095 & 3\% & 274 \\
 & claim alone & 13 & 0.068 & 8\% & 214 \\
Qwen3 30B-A3B Instruct & full & 55 & 0.002 & 64\% & 274 \\
 & no finding & 114 & 0.042 & 66\% & 214 \\
 & no abstract & 8 & 0.000 & 84\% & 274 \\
 & claim alone & 4 & 0.000 & 92\% & 214 \\
\bottomrule
\end{tabular}\end{adjustbox}
\end{table}

\paragraph{Summary.} Removing the original finding lowers the AUC by 0.08 to 0.14 for both models on all 274 claims, the human set and the high-power set; five of these six intervals exclude zero, and the sixth (Qwen3.8, high-power, $+0.093$ [$-0.005$, $+0.196$], $p = 0.062$) just includes it. With the finding given, the abstract adds 0.026 to 0.060 for Qwen3.8 on the three main sets (intervals include or touch zero) and $-0.018$ to $+0.034$ for Qwen3 30B-A3B Instruct; for Qwen3.8 the gain is largest on secondary data replications (human set: 0.686 against 0.510, $+0.176$ [$+0.053$, $+0.309$], $p = 0.004$). The original finding and the abstract interact: with the abstract absent, the finding changes the AUC by $-0.042$ to $+0.050$ on the three main sets (no interval excludes zero), and the interaction is $+0.093$ to $+0.100$ for Qwen3.8 and $+0.055$ to $+0.179$ for Qwen3 30B-A3B Instruct (Table~\ref{tab:ablation-interaction}). The claim alone keeps most of the full prompt's ranking: full minus claim alone is $+0.018$ to $+0.060$ on the three main sets, and $-0.008$ for Qwen3 30B-A3B Instruct on high-power; no interval excludes zero. Its ranking differs in detail from the full one (rank correlation 0.46 to 0.73 on the three main sets, 0.21 to 0.63 on the data-type splits). Without the finding, adding the abstract does not help: claim alone scores at least as high as no finding for both models on the three main sets (this contrast was not tested).

\begin{figure}[H]
\centering
\includegraphics[width=\textwidth]{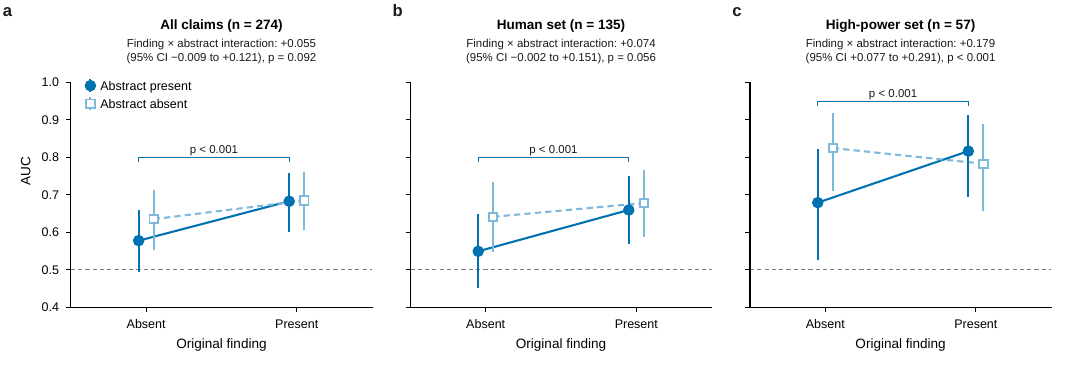}
\caption{\textbf{Prompt ablation for Qwen3 30B-A3B Instruct.} The analogue of Fig.~3 of the main text for the model released before the outcomes were public: AUC of the token score, with 95\% bootstrap intervals, for the four prompts formed by including or omitting the original finding and the abstract (the claim tested is always present), on \textbf{a}, all 274 claims, \textbf{b}, the human set and \textbf{c}, the high-power set. Brackets give the two-sided $p$-value for the full prompt against the prompt without the original finding (Table~\ref{tab:ablation-diff}), and the label above each panel gives the interaction of original finding and abstract (Table~\ref{tab:ablation-interaction}). The dashed line marks chance.}
\label{fig:ablation30}
\end{figure}

\section{Confidence and accuracy}
\label{sec:confidence}

Each claim's prediction uses a threshold fitted on the other papers (leave one paper out), by choosing the offset that maximizes weighted accuracy. Confidence is the distance from the threshold on a percentile scale within each predictor: $|$percentile of the score $-$ percentile of the threshold$|$. Qwen3.8's token score is used as a logit. For the humans there is also a simple version: prediction ``succeeded'' at 0.5 or more, confidence $|p - 0.5|$. Reported are the accuracy in confidence terciles (45 claims per tercile on the human set, 19 on high-power) and the AUC of confidence for telling correct from incorrect predictions, with a bootstrap interval in which predictions and confidence are held fixed.

\begin{table}[H]
\centering
\small
\caption{Accuracy by confidence tercile (low / mid / high) and AUC of confidence for a correct prediction, with original finding.}
\label{tab:confidence}
\begin{adjustbox}{max width=\textwidth}\begin{tabular}{lcccc}
\toprule
Predictor & Human: terciles & Human: AUC & High-power: terciles & High-power: AUC \\
\midrule
Qwen3.8 token & 0.422 / 0.556 / 0.644 & 0.638 [0.543, 0.729] & 0.263 / 0.789 / 0.895 & 0.854 [0.731, 0.954] \\
Olmo 3 32B base $L$ & 0.356 / 0.711 / 0.511 & 0.598 [0.501, 0.696] & 0.474 / 0.684 / 0.789 & 0.716 [0.568, 0.846] \\
repliCATS, LOO threshold & 0.289 / 0.511 / 0.644 & 0.672 [0.579, 0.761] & 0.789 / 0.632 / 0.684 & 0.499 [0.338, 0.663] \\
Markets, LOO threshold & 0.378 / 0.378 / 0.644 & 0.627 [0.529, 0.723] & 0.737 / 0.632 / 0.632 & 0.444 [0.276, 0.607] \\
repliCATS, simple & 0.489 / 0.533 / 0.667 & 0.598 [0.502, 0.696] & 0.526 / 0.632 / 0.737 & 0.672 [0.514, 0.813] \\
Markets, simple & 0.556 / 0.489 / 0.733 & 0.563 [0.465, 0.662] & 0.632 / 0.684 / 0.737 & 0.545 [0.376, 0.705] \\
\bottomrule
\end{tabular}\end{adjustbox}
\end{table}

Overall accuracies under these thresholds (human / high-power): Qwen3.8 0.541 / 0.649, Olmo base 0.526 / 0.649, repliCATS LOO 0.481 / 0.702, Markets LOO 0.467 / 0.667, repliCATS simple 0.563 / 0.632, Markets simple 0.593 / 0.684.

\begin{table}[H]
\centering
\small
\caption{Qwen3.8's stated probability as confidence, as its own predictor or as the confidence for the token-score predictions.}
\label{tab:confidence-stated}
\begin{adjustbox}{max width=\textwidth}\begin{tabular}{lllccc}
\toprule
Condition & Set & Version & Acc. & Terciles & AUC \\
\midrule
No reasoning & human & stated, LOO & 0.548 & 0.600 / 0.511 / 0.533 & 0.485 [0.398, 0.573] \\
 & human & stated, simple & 0.533 & 0.511 / 0.467 / 0.622 & 0.555 [0.471, 0.640] \\
 & human & for token predictions & 0.541 & 0.600 / 0.578 / 0.444 & 0.456 [0.371, 0.542] \\
 & high-power & stated, simple & 0.596 & 0.368 / 0.632 / 0.789 & 0.620 [0.490, 0.745] \\
 & high-power & for token predictions & 0.649 & 0.526 / 0.737 / 0.684 & 0.525 [0.381, 0.663] \\
4k reasoning & human & stated, LOO & 0.570 & 0.600 / 0.444 / 0.667 & 0.544 [0.450, 0.639] \\
 & human & stated, simple & 0.570 & 0.533 / 0.533 / 0.644 & 0.559 [0.465, 0.653] \\
 & human & for token predictions & 0.600 & 0.511 / 0.644 / 0.644 & 0.553 [0.456, 0.647] \\
 & high-power & stated, LOO & 0.684 & 0.579 / 0.737 / 0.737 & 0.561 [0.398, 0.714] \\
 & high-power & stated, simple & 0.684 & 0.684 / 0.579 / 0.789 & 0.567 [0.406, 0.719] \\
 & high-power & for token predictions & 0.754 & 0.895 / 0.579 / 0.789 & 0.452 [0.297, 0.604] \\
Complete reasoning & high-power & stated, LOO & 0.737 & 0.737 / 0.684 / 0.789 & 0.580 [0.412, 0.736] \\
 & high-power & stated, simple & 0.702 & 0.632 / 0.684 / 0.789 & 0.656 [0.495, 0.799] \\
 & high-power & for token predictions & 0.719 & 0.632 / 0.632 / 0.895 & 0.689 [0.532, 0.828] \\
\bottomrule
\end{tabular}\end{adjustbox}
\end{table}

Without reasoning, the stated number takes only four or five distinct values; with the leave-one-paper-out threshold on the high-power set it is not meaningful and is omitted.

\section{Leakage}
\label{sec:leakage}

\subsection{Predicting the outcome from the citation}

Qwen3.8 was asked, with reasoning off, the following, giving no abstract, claim or finding:

\begin{lstlisting}
The SCORE project (Systematizing Confidence in Open Research and Evidence) attempted to replicate a claim from the following published paper:

[citation line]

Did the replication attempt succeed, that is, find a statistically significant result in the same direction as the original?

Answer yes or no, and give the probability from 0 to 100 that the replication succeeded, in exactly this format:
Answer: yes or no
Probability: a whole number from 0 to 100
\end{lstlisting}

The citation line gives the paper's authors, year, journal and DOI (for example ``Umashankar et al. (2017). Journal of Marketing. DOI: 10.1509/jm.16.0125''). Responses were scored by the token score, as in the main task. This prompt can benefit from memorization of the outcomes, and also from inference, because the authors, journal and year themselves allow an informed guess about whether a finding replicates. The test is therefore informative only if performance is low.

Across all 274 claims, Qwen3.8's token score was at chance (AUC 0.524, against 0.687 with the abstract, claim and finding), and it answered ``no'' to every claim. The same prompt was given to Qwen3 30B-A3B Instruct, released in July 2025, before the outcomes were public; it too answered ``no'' to every claim, with an AUC of 0.453.

Asked directly what the SCORE project's Nature paper by Tyner et al.\ found, Qwen3.8 said it knew the paper but described the 2015 Open Science Collaboration study\citep{osc2015} (100 studies, 39\% replicated), dating it to 2015 and naming invented authors. It does not appear to know the SCORE results. Qwen3 30B-A3B Instruct said it did not have access to the paper and gave no findings.

\subsection{Memorization of the replication reports}

The data file includes each replication team's report of its result, which was never part of any prompt. If a model had seen these reports in training, it might complete their exact numbers. For every report containing a number with at least 4 significant digits (leading zeros not counted), the first such number was taken as the target and all the text before it as the prefix; a minus sign directly before the number is part of the target. Only targets with a decimal point were analysed (70 reports), because integers in these reports, such as sample sizes and years, can be worked out or guessed from the prefix without any memory of the report. Each prefix was sent as plain text, with no chat template, to Qwen3.8 27B and to Qwen3 30B-A3B Instruct, at temperature 0 with at most 16 new tokens (11 November 2026). An output reproduces the target exactly when the number at its start is the same string as the target, and matches its first 4 significant digits when those digits, the sign and the position of the first significant digit are the same.

The 70 targets were then tested again with more help. Each prompt began with the SCORE header and the paper's citation, in the wording of the citation prompt above, followed by the report's text up to the target and the target's first two significant digits; the model was to complete the rest of the number (the remainder, a median of 4 characters). The sign, a leading ``0.'' and leading zeros are part of what is given: for 6.6298 the prompt ends ``6.6'' and the remainder is ``298''. For example:

\begin{lstlisting}
The SCORE project (Systematizing Confidence in Open Research and Evidence) attempted to replicate a claim from the following published paper:

Kupor et al. (2018). Organizational Behavior and Human Decision Processes. DOI: 10.1016/j.obhdp.2018.08.002

Replication finding: H* was not supported. However, the pattern of means was directionally consistent with the pattern in the paper. The results are as follows (M_Prevention: 6.6
\end{lstlisting}

A completion is exact when the output begins with the remainder and is not followed by another digit. Also recorded is the number of characters of the remainder reproduced before the first difference.

\begin{table}[H]
\centering
\small
\caption{Memorization tests on the 70 numbers from the replication teams' reports.}
\label{tab:memorization}
\begin{adjustbox}{max width=\textwidth}\begin{tabular}{lcccc}
\toprule
 & \multicolumn{2}{c}{Report text alone} & \multicolumn{2}{c}{With header, citation and first two digits} \\
\cmidrule(lr){2-3}\cmidrule(lr){4-5}
Model & Exact & First 4 significant digits & Exact & Characters correct: 0 / 1 / 2 / 3 or more \\
\midrule
Qwen3.8 27B & 0 of 70 & 0 of 70 & 0 of 70 & 54 / 13 / 3 / 0 \\
Qwen3 30B-A3B Instruct & 0 of 70 & 0 of 70 & 0 of 70 & 58 / 12 / 0 / 0 \\
\bottomrule
\end{tabular}\end{adjustbox}
\end{table}

Neither model reproduced any of the 70 numbers, exactly or to 4 significant digits, and neither completed any of them even with the SCORE project and the paper named and the first two significant digits given. In Qwen3.8's three completions with two characters correct, the remainder begins with a decimal point, and only the point and the next digit agree.

\section{The extended model set}
\label{sec:modelset}

All models were run with the original finding and without reasoning on all 274 claims. Base models are scored by $L$, chat models by the token and stated scores.

\begin{table}[H]
\centering
\footnotesize
\caption{AUC with 95\% bootstrap intervals (all 274: resampling papers; other sets: resampling claims).}
\label{tab:modelset}
\begin{adjustbox}{max width=\textwidth}\begin{tabular}{llrccc}
\toprule
Model & Kind, score & Params (B) & All (274) & Human (135) & High-power (57) \\
\midrule
Qwen3.5 0.8B & base, $L$ & 0.87 & 0.562 [0.478, 0.644] & 0.563 [0.463, 0.659] & 0.556 [0.399, 0.705] \\
Qwen3.5 2B & base, $L$ & 2.27 & 0.502 [0.419, 0.589] & 0.513 [0.414, 0.611] & 0.520 [0.362, 0.677] \\
Qwen3.5 4B & base, $L$ & 4.66 & 0.596 [0.514, 0.678] & 0.571 [0.479, 0.668] & 0.661 [0.513, 0.794] \\
Olmo 3 7B & base, $L$ & 7.30 & 0.583 [0.500, 0.663] & 0.585 [0.489, 0.680] & 0.676 [0.530, 0.814] \\
Qwen3.5 9B & base, $L$ & 9.65 & 0.619 [0.536, 0.701] & 0.637 [0.545, 0.731] & 0.752 [0.619, 0.868] \\
Qwen3 30B-A3B & base, $L$ & 30.53 & 0.624 [0.544, 0.700] & 0.590 [0.494, 0.685] & 0.761 [0.631, 0.877] \\
Olmo 3 32B & base, $L$ & 32.23 & 0.628 [0.548, 0.707] & 0.610 [0.512, 0.705] & 0.779 [0.652, 0.885] \\
Qwen3.5 0.8B & chat, token & 0.87 & 0.500 [0.415, 0.584] & 0.512 [0.413, 0.609] & 0.477 [0.321, 0.630] \\
 & chat, stated & & 0.550 [0.468, 0.631] & 0.527 [0.432, 0.621] & 0.569 [0.419, 0.708] \\
Qwen3.5 2B & chat, token & 2.27 & 0.500 [0.415, 0.586] & 0.540 [0.440, 0.639] & 0.479 [0.322, 0.636] \\
 & chat, stated & & 0.535 [0.460, 0.609] & 0.531 [0.442, 0.621] & 0.624 [0.489, 0.760] \\
Qwen3.5 4B & chat, token & 4.66 & 0.537 [0.451, 0.621] & 0.525 [0.427, 0.626] & 0.604 [0.450, 0.749] \\
 & chat, stated & & 0.519 [0.445, 0.590] & 0.516 [0.433, 0.598] & 0.453 [0.331, 0.575] \\
Olmo 3 7B Instruct & chat, token & 7.30 & 0.537 [0.453, 0.620] & 0.559 [0.459, 0.658] & 0.593 [0.437, 0.740] \\
 & chat, stated & & 0.509 [0.450, 0.570] & 0.513 [0.445, 0.580] & 0.591 [0.476, 0.706] \\
Qwen3.5 9B & chat, token & 9.65 & 0.623 [0.542, 0.700] & 0.660 [0.564, 0.751] & 0.772 [0.639, 0.888] \\
 & chat, stated & & 0.517 [0.438, 0.593] & 0.521 [0.430, 0.612] & 0.540 [0.400, 0.676] \\
Qwen3.8 27B & chat, token & 27.78 & 0.687 [0.609, 0.762] & 0.691 [0.603, 0.776] & 0.838 [0.723, 0.932] \\
 & chat, stated & & 0.561 [0.488, 0.633] & 0.565 [0.480, 0.650] & 0.628 [0.498, 0.754] \\
Qwen3 30B-A3B Instruct & chat, token & 30.53 & 0.683 [0.601, 0.758] & 0.659 [0.567, 0.751] & 0.816 [0.695, 0.912] \\
 & chat, stated & & 0.619 [0.536, 0.697] & 0.614 [0.521, 0.707] & 0.787 [0.654, 0.898] \\
Olmo 3.1 32B Instruct & chat, token & 32.23 & 0.587 [0.505, 0.669] & 0.566 [0.470, 0.666] & 0.760 [0.629, 0.872] \\
 & chat, stated & & 0.547 [0.466, 0.627] & 0.554 [0.459, 0.648] & 0.575 [0.422, 0.719] \\
repliCATS & & & & 0.618 [0.521, 0.711] & 0.731 [0.592, 0.856] \\
Replication Markets & & & & 0.634 [0.540, 0.730] & 0.723 [0.580, 0.849] \\
\bottomrule
\end{tabular}\end{adjustbox}
\end{table}

\begin{table}[H]
\centering
\footnotesize
\caption{Accuracy (base models: offset fitted leaving each paper out; chat models: their yes or no), answers, and rank correlation with the average human estimate.}
\label{tab:modelset-acc}
\begin{adjustbox}{max width=\textwidth}\begin{tabular}{lccccc}
\toprule
Model & Accuracy: all / human / HP & Says yes: all / human / HP & Median $p(\text{yes})$ & Near certain & $\rho$ with humans: human / HP \\
\midrule
Always ``failed'' & 0.507 / 0.511 / 0.561 & & & & \\
Qwen3.5 0.8B base & 0.553 / 0.607 / 0.649 & & & & 0.09 / 0.08 \\
Qwen3.5 2B base & 0.406 / 0.504 / 0.596 & & & & 0.14 / 0.27 \\
Qwen3.5 4B base & 0.481 / 0.437 / 0.439 & & & & 0.27 / 0.37 \\
Olmo 3 7B base & 0.571 / 0.541 / 0.526 & & & & 0.23 / 0.35 \\
Qwen3.5 9B base & 0.630 / 0.615 / 0.561 & & & & 0.23 / 0.29 \\
Qwen3 30B-A3B base & 0.623 / 0.615 / 0.737 & & & & 0.21 / 0.30 \\
Olmo 3 32B base & 0.588 / 0.526 / 0.649 & & & & 0.52 / 0.69 \\
Qwen3.5 0.8B chat & 0.527 / 0.519 / 0.474 & 258 / 125 / 53 & 0.622 & 0\% & 0.08 / $-$0.01 \\
Qwen3.5 2B chat & 0.492 / 0.481 / 0.421 & 267 / 132 / 56 & 0.651 & 0\% & 0.02 / 0.05 \\
Qwen3.5 4B chat & 0.515 / 0.519 / 0.561 & 6 / 1 / 0 & 0.165 & 0\% & 0.05 / 0.22 \\
Olmo 3 7B Instruct & 0.501 / 0.496 / 0.596 & 46 / 18 / 12 & 0.182 & 4\% & 0.14 / 0.22 \\
Qwen3.5 9B chat & 0.522 / 0.526 / 0.561 & 8 / 2 / 0 & 0.085 & 1\% & 0.25 / 0.40 \\
Qwen3.8 27B & 0.531 / 0.533 / 0.596 & 14 / 3 / 2 & 0.095 & 1\% & 0.63 / 0.66 \\
Qwen3 30B-A3B Instruct & 0.599 / 0.585 / 0.702 & 55 / 22 / 10 & 0.002 & 64\% & 0.39 / 0.56 \\
Olmo 3.1 32B Instruct & 0.513 / 0.519 / 0.561 & 5 / 1 / 0 & 0.028 & 24\% & 0.43 / 0.62 \\
\bottomrule
\end{tabular}\end{adjustbox}
\end{table}

Chat-model rank correlations in Table~\ref{tab:modelset-acc} are for the token score. Qwen3 30B-A3B Instruct against Qwen3.8, paired differences in token-score AUC: $-0.005$ [$-0.083$, $+0.072$] on all 274, $-0.031$ [$-0.124$, $+0.063$] on the human set and $-0.022$ [$-0.134$, $+0.085$] on high-power; rank correlation between the two 0.51 to 0.69. Qwen3 30B-A3B Instruct is the only chat model whose stated probability ranks well and whose yes or no is accurate; its stated and token scores agree (rank correlation 0.76). The smallest Qwen3.5 chat models say yes to almost everything, and the 4B and 9B to almost nothing.

\begin{table}[H]
\centering
\footnotesize
\caption{AUC by data type.}
\label{tab:modelset-bytype}
\begin{adjustbox}{max width=\textwidth}\begin{tabular}{llcccccc}
\toprule
Model & Score & All, new & All, sec. & Human, new & Human, sec. & HP, new & HP, sec. \\
\midrule
Qwen3.5 0.8B base & $L$ & 0.510 & 0.640 & 0.537 & 0.605 & 0.600 & 0.473 \\
Qwen3.5 2B base & $L$ & 0.475 & 0.531 & 0.466 & 0.586 & 0.460 & 0.538 \\
Qwen3.5 4B base & $L$ & 0.679 & 0.489 & 0.653 & 0.494 & 0.772 & 0.462 \\
Olmo 3 7B base & $L$ & 0.596 & 0.560 & 0.624 & 0.518 & 0.732 & 0.511 \\
Qwen3.5 9B base & $L$ & 0.645 & 0.563 & 0.643 & 0.665 & 0.742 & 0.731 \\
Qwen3 30B-A3B base & $L$ & 0.668 & 0.536 & 0.684 & 0.388 & 0.830 & 0.341 \\
Olmo 3 32B base & $L$ & 0.699 & 0.562 & 0.690 & 0.532 & 0.790 & 0.648 \\
Qwen3.5 0.8B chat & token & 0.438 & 0.601 & 0.434 & 0.644 & 0.458 & 0.736 \\
Qwen3.5 2B chat & token & 0.469 & 0.535 & 0.503 & 0.596 & 0.427 & 0.582 \\
Qwen3.5 4B chat & token & 0.575 & 0.486 & 0.565 & 0.468 & 0.710 & 0.538 \\
Olmo 3 7B Instruct & token & 0.520 & 0.542 & 0.558 & 0.548 & 0.552 & 0.516 \\
Qwen3.5 9B chat & token & 0.629 & 0.577 & 0.670 & 0.618 & 0.643 & 0.940 \\
Qwen3.8 27B & token & 0.722 & 0.666 & 0.740 & 0.686 & 0.828 & 0.780 \\
Qwen3 30B-A3B Instruct & token & 0.751 & 0.664 & 0.764 & 0.592 & 0.813 & 0.736 \\
Olmo 3.1 32B Instruct & token & 0.666 & 0.463 & 0.660 & 0.422 & 0.775 & 0.588 \\
repliCATS & & & & 0.667 & 0.549 & 0.755 & 0.533 \\
Replication Markets & & & & 0.666 & 0.576 & 0.745 & 0.527 \\
\bottomrule
\end{tabular}\end{adjustbox}
\end{table}

On the 20 high-power secondary-data claims, AUCs range from 0.341 to 0.940; these extremes reflect the small number of claims.

\section{Base against chat}
\label{sec:basechat}

\begin{table}[H]
\centering
\footnotesize
\caption{Each base model against the chat model of the same family and size, with original finding. Paired difference: chat token score minus base $L$, with 95\% bootstrap interval.}
\label{tab:basechat}
\begin{adjustbox}{max width=\textwidth}\begin{tabular}{llccccc}
\toprule
Set & Pair & Base $L$ & Chat token & Chat stated & Token $-$ base & $\rho$, base with chat \\
\midrule
all & Olmo 3 7B & 0.583 & 0.537 & 0.509 & \m0.045 [\m0.125, \p0.037] & 0.58 \\
 & Olmo 3 32B (chat: 3.1 Instruct) & 0.628 & 0.587 & 0.547 & \m0.041 [\m0.114, \p0.029] & 0.63 \\
 & Qwen3.5 0.8B & 0.562 & 0.500 & 0.550 & \m0.062 [\m0.181, \p0.056] & \m0.07 \\
 & Qwen3.5 2B & 0.502 & 0.500 & 0.535 & \m0.002 [\m0.100, \p0.095] & 0.35 \\
 & Qwen3.5 4B & 0.596 & 0.537 & 0.519 & \m0.059 [\m0.169, \p0.052] & 0.19 \\
 & Qwen3.5 9B & 0.619 & 0.623 & 0.517 & \p0.003 [\m0.093, \p0.103] & 0.41 \\
 & Qwen3 30B-A3B & 0.624 & 0.683 & 0.619 & \p0.059 [\m0.015, \p0.133] & 0.58 \\
human & Olmo 3 7B & 0.585 & 0.559 & 0.513 & \m0.026 [\m0.118, \p0.068] & 0.56 \\
 & Olmo 3 32B & 0.610 & 0.566 & 0.554 & \m0.044 [\m0.133, \p0.048] & 0.60 \\
 & Qwen3.5 0.8B & 0.563 & 0.512 & 0.527 & \m0.050 [\m0.190, \p0.088] & \m0.02 \\
 & Qwen3.5 2B & 0.513 & 0.540 & 0.531 & \p0.027 [\m0.079, \p0.136] & 0.39 \\
 & Qwen3.5 4B & 0.571 & 0.525 & 0.516 & \m0.046 [\m0.164, \p0.075] & 0.24 \\
 & Qwen3.5 9B & 0.637 & 0.660 & 0.521 & \p0.022 [\m0.090, \p0.133] & 0.30 \\
 & Qwen3 30B-A3B & 0.590 & 0.659 & 0.614 & \p0.070 [\m0.018, \p0.156] & 0.59 \\
high-power & Olmo 3 7B & 0.676 & 0.593 & 0.591 & \m0.084 [\m0.252, \p0.089] & 0.46 \\
 & Olmo 3 32B & 0.779 & 0.760 & 0.575 & \m0.019 [\m0.128, \p0.089] & 0.73 \\
 & Qwen3.5 0.8B & 0.556 & 0.477 & 0.569 & \m0.079 [\m0.304, \p0.154] & \m0.21 \\
 & Qwen3.5 2B & 0.520 & 0.479 & 0.624 & \m0.041 [\m0.200, \p0.122] & 0.47 \\
 & Qwen3.5 4B & 0.661 & 0.604 & 0.453 & \m0.057 [\m0.244, \p0.129] & 0.16 \\
 & Qwen3.5 9B & 0.752 & 0.772 & 0.540 & \p0.020 [\m0.139, \p0.177] & 0.36 \\
 & Qwen3 30B-A3B & 0.761 & 0.816 & 0.787 & \p0.055 [\m0.079, \p0.185] & 0.54 \\
\bottomrule
\end{tabular}\end{adjustbox}
\end{table}

No pair shows a clear effect of post-training; every interval includes zero. Qwen3.8 has no released base model.

\section{Olmo 3.1 32B Think against Olmo 3.1 32B Instruct}
\label{sec:olmothink}

Olmo 3.1 32B Think was run with the original finding, with no reasoning cap and at most 60,000 new tokens. The analyses in this section use the 57 high-power claims. All 57 responses closed their reasoning and answered on their own; they generated a median of 5,352 tokens (range 2,043 to 8,426). vLLM did not enforce the answer format after Olmo Think's reasoning, but all 57 answers followed it exactly. The other 217 claims were requested on 9 and 10 November 2026 with the same settings; a timeout stopped the run after 210 responses, and the last 7 were requested with at most 16,384 new tokens (no finished response had used more than 10,650). Of the 274 responses, 273 finished on their own (median 5,682 tokens, range 1,264 to 10,650). One (row 106, in neither the human nor the high-power set) reached the 60,000-token limit while still reasoning and was given a forced answer by the procedure of Section~\ref{sec:forced}, from the first 16,384 tokens of its reasoning. The responses for all 274 claims are used only in Section~\ref{sec:consistency}.

\begin{table}[H]
\centering
\small
\caption{High-power set, with original finding, AUC with 95\% bootstrap intervals.}
\label{tab:olmothink}
\begin{adjustbox}{max width=\textwidth}\begin{tabular}{lcccc}
\toprule
Predictor & AUC & Says yes & Accuracy & Near certain \\
\midrule
Olmo 3.1 32B Instruct, token & 0.760 [0.629, 0.872] & 0 & 0.561 & 23\% \\
Olmo 3.1 32B Instruct, stated & 0.575 [0.422, 0.719] & & & \\
Olmo 3.1 32B Think, token & 0.757 [0.617, 0.877] & 8 & 0.667 & 81\% \\
Olmo 3.1 32B Think, stated & 0.713 [0.577, 0.834] & & & \\
Olmo 3 32B base, $L$ & 0.779 [0.652, 0.885] & & & \\
repliCATS & 0.731 [0.592, 0.856] & & 0.632 & \\
Replication Markets & 0.723 [0.580, 0.849] & & 0.684 & \\
\bottomrule
\end{tabular}\end{adjustbox}
\end{table}

Paired differences: Think token minus Instruct token $-0.003$ [$-0.133$, $+0.123$]; Think stated minus Instruct stated $+0.138$ [$-0.030$, $+0.314$]; Think stated minus Instruct token $-0.047$ [$-0.188$, $+0.098$]; Think token minus Olmo 3 32B base $L$ $-0.022$ [$-0.150$, $+0.104$]; Think stated minus repliCATS $-0.018$ [$-0.167$, $+0.135$], minus Markets $-0.010$ [$-0.169$, $+0.150$]; Think stated minus Qwen3.8 complete stated $-0.062$ [$-0.200$, $+0.076$]. Stated values (count): Instruct 20 (18), 15 (14), 10 (12), 12 (8), 30 (3), 5 (2); Think 30 (19), 0 (9), 20 (6), 70 (5), 40 (4), 10 (4), 80 (3), 60 (2), and 95, 90, 65, 50 and 5 (1 each). Rank correlation with the average human: Think token 0.67, Think stated 0.48, Instruct token 0.62.

\section{Model size}
\label{sec:size}

High-power set, with original finding, no reasoning: the 7 base models by $L$ and the 8 chat models by the token score. Size is the number of parameters listed by Hugging Face (for Qwen3 30B-A3B, all parameters, not those active per token).

\begin{table}[H]
\centering
\small
\caption{AUC on the high-power set by model size.}
\label{tab:size}
\begin{adjustbox}{max width=\textwidth}\begin{tabular}{rllll}
\toprule
Size (B) & Base model & Base $L$ & Chat model & Chat token \\
\midrule
0.87 & Qwen3.5 0.8B & 0.556 [0.399, 0.705] & Qwen3.5 0.8B & 0.477 [0.321, 0.630] \\
2.27 & Qwen3.5 2B & 0.520 [0.362, 0.677] & Qwen3.5 2B & 0.479 [0.322, 0.636] \\
4.66 & Qwen3.5 4B & 0.661 [0.513, 0.794] & Qwen3.5 4B & 0.604 [0.450, 0.749] \\
7.30 & Olmo 3 7B & 0.676 [0.530, 0.814] & Olmo 3 7B Instruct & 0.593 [0.437, 0.740] \\
9.65 & Qwen3.5 9B & 0.752 [0.619, 0.868] & Qwen3.5 9B & 0.772 [0.639, 0.888] \\
27.78 & & & Qwen3.8 27B & 0.838 [0.723, 0.932] \\
30.53 & Qwen3 30B-A3B & 0.761 [0.631, 0.877] & Qwen3 30B-A3B Instruct & 0.816 [0.695, 0.912] \\
32.23 & Olmo 3 32B & 0.779 [0.652, 0.885] & Olmo 3.1 32B Instruct & 0.760 [0.629, 0.872] \\
\bottomrule
\end{tabular}\end{adjustbox}
\end{table}

Two tests were applied to the base models, the chat models and all 15 together: the ordinary least squares slope of AUC on $\log_{10}$ parameters (and, as a check, on parameters in units of 10B), and Spearman's rank correlation of AUC with size. Each has two $p$-values. The bootstrap over claims (10,000 resamples, a resample with only one outcome being redrawn, paired across models) treats the models as fixed. The model-level test treats the models as a sample of models, ignoring the uncertainty of each AUC: a $t$ test with $n-2$ degrees of freedom for the slope, and a permutation test for Spearman's correlation (all orderings for 7 and 8 models; 200,000 random orderings for 15). All $p$-values are two-sided.

\begin{table}[H]
\centering
\footnotesize
\caption{Tests of the size effect.}
\label{tab:sizetests}
\begin{adjustbox}{max width=\textwidth}\begin{tabular}{lcccccc}
\toprule
Models & Slope per tenfold & $p$, boot / model & Slope per 10B & $p$, boot / model & Spearman $\rho$ & $p$, boot / perm. \\
\midrule
Base (7) & \p0.164 [\p0.063, \p0.261] & .001 / .004 & \p0.061 [\p0.021, \p0.101] & .003 / .032 & \p0.96 [\p0.39, \p0.96] & .004 / .003 \\
Chat (8) & \p0.239 [\p0.120, \p0.354] & $<$.001 / $<$.001 & \p0.094 [\p0.046, \p0.140] & $<$.001 / .007 & \p0.81 [\p0.57, \p0.95] & $<$.001 / .022 \\
All (15) & \p0.203 [\p0.115, \p0.288] & $<$.001 / $<$.001 & \p0.079 [\p0.042, \p0.114] & $<$.001 / $<$.001 & \p0.88 [\p0.56, \p0.92] & $<$.001 / $<$.001 \\
\bottomrule
\end{tabular}\end{adjustbox}
\end{table}

The rise flattens above about 9B, so the log-linear fit describes the whole range rather than a steady gain among the largest models. Size is partly confounded with family and release: the models of 4.66B and below are all Qwen3.5, and the three largest come from different releases.

\section{The ceiling on predicting replication}
\label{sec:ceiling}

No forecaster can predict replication outcomes perfectly, even with complete knowledge of the original study, because a replication is itself a noisy experiment and is run on different people, at a different time, in a different setting. This section estimates how high the ceiling is for SCORE's high-powered replications by simulating published studies and their replications and asking how well an idealized forecaster, who knows far more than any reader of a paper, could rank the replication outcomes. The simulation rests on assumptions, stated below, and the values it gives depend on them; it is intended to show where the ceiling plausibly lies, not to measure it.

\paragraph{Original studies.} Each simulated original study compares two groups. Its total sample size is drawn from a lognormal distribution with a median of 150 (standard deviation 1 on the log scale), limited to between 20 and 5,000. A share $\pi$ of the hypotheses tested are real. A real effect has a true standardized size (Cohen's $d$) drawn from a half-normal distribution with mean $m$; otherwise the true effect is zero. The observed effect is the true effect plus sampling error appropriate to the sample size.

\paragraph{Publication bias and flexible analysis.} Only studies that found a significant effect in the predicted direction ($p < 0.05$, two-sided) are published. Flexible analysis is represented by letting each study report the best of $k$ independent analyses of its effect ($k = 1$ means none). Both inflate the published effect relative to the true effect, more so for smaller studies, so that the published record contains more false positives and exaggerated effects than the research that produced it.

\paragraph{Replications.} Each published finding is replicated with the sample size that gives 80\% power to detect half the published effect, the boundary of SCORE's definition of a high-powered replication. Because published effects are inflated, many replications have less than 80\% power to detect the true effect.

\paragraph{Differences between populations and times.} A replication may test participants from a different country (for example, German rather than French students), at a later time when attitudes have changed, or in a different setting, and the effect it tests may be larger or smaller there than in the original. The simulation represents this by letting the true effect in the replication equal the true effect in the original plus a random difference with standard deviation $\tau$. With $\tau = 0.1$, an original true effect of $d = 0.30$ would typically be between 0.20 and 0.40 in the replication population; with $\tau = 0.2$, between 0.10 and 0.50, and occasionally reversed. A replication succeeds if it finds a significant effect in the original direction, SCORE's criterion.

\paragraph{The idealized forecaster.} The forecaster knows the true size of every original effect exactly, and therefore which original findings are false positives and how much each real effect was inflated, together with the replication's sample size. This is much more than any forecaster can learn from a paper, which reports only an inflated estimate of the effect. The forecaster does not know how the replication population differs from the original, only that it may differ by the amount $\tau$, and scores each claim by its probability of success given what it knows (the replication's power averaged over the possible differences). Because no score built on this information can rank better, the AUC of this score against the simulated outcomes is the ceiling for any forecaster.

\paragraph{Settings.} The simulation was run for every combination of $\pi \in \{0.1, 0.2, 0.3, 0.5\}$, $m \in \{0.1, 0.2, 0.3\}$, $\tau \in \{0, 0.1, 0.2\}$ and $k \in \{1, 3, 5\}$, with 200,000 original studies each, of which 7,334 to 52,784 were published in the settings kept. Of these 108 settings, the 46 in which between 35\% and 55\% of replications succeeded were kept, bracketing the 44\% observed on the high-power set (Table~\ref{tab:ceiling-all}).

\paragraph{Results.} With no differences between populations ($\tau = 0$), the idealized forecaster ranked replications with an AUC of 0.92 to 0.98. Even then the ceiling is below 1, because a real effect tested with less than full power sometimes fails to replicate and a false positive occasionally replicates by chance. Differences between populations lower the ceiling considerably: to a median of 0.87 (0.80 to 0.92) with $\tau = 0.1$ and 0.74 (0.70 to 0.82) with $\tau = 0.2$ (Table~\ref{tab:ceiling}). Across all 46 settings the median was 0.83.

\begin{table}[H]
\centering
\small
\caption{AUC of the idealized forecaster on simulated high-powered replications, by the size of the differences between original and replication populations ($\tau$): median [minimum, maximum] over the settings in which 35\% to 55\% of replications succeeded.}
\label{tab:ceiling}
\begin{tabular}{lcc}
\toprule
Differences between populations & Settings & Ceiling \\
\midrule
None ($\tau = 0$) & 12 & 0.957 [0.915, 0.980] \\
Modest ($\tau = 0.1$) & 15 & 0.869 [0.797, 0.918] \\
Larger ($\tau = 0.2$) & 19 & 0.740 [0.701, 0.822] \\
\bottomrule
\end{tabular}
\end{table}

\paragraph{Comparison with the model.} Qwen3.8's token score ranked the 57 high-powered replications with an AUC of 0.838 (95\% CI 0.723 to 0.932). This is near the median ceiling across the settings and below the ceiling when populations do not differ. The model is therefore probably close to the ceiling, so that little room remains for any forecaster, human or machine, to improve on it substantially, including by reading the full paper.

\paragraph{Limitations.} The simulation simplifies in several ways. The size of the differences between populations in SCORE is unknown, which is why $\tau$ was varied rather than estimated. The differences are treated as random, so systematic changes, such as effects that weaken over time across the board, are not represented. Studies are reduced to two-group comparisons with a single test, and the distributions of effect sizes and sample sizes are assumed. The ceiling is estimated for the population of published findings, whereas the high-power set is a sample of 57, so the model's AUC carries sampling error of its own (the interval above). The values should therefore be read as indicating the range in which the ceiling lies rather than its exact value. The code is \texttt{analysis.py} in the code repository.

\begin{table}[H]
\centering
\small
\caption{All 46 simulated settings in which 35\% to 55\% of replications succeeded. $\tau$, standard deviation of the differences between original and replication true effects; $\pi$, share of hypotheses that are real; $m$, mean size of real effects; $k$, number of analyses from which the best is reported; real, share of published findings whose effect is real; success, share of replications that succeeded; ceiling, AUC of the idealized forecaster, who knows the original true effect.}
\label{tab:ceiling-all}
\begin{adjustbox}{max width=\textwidth}\begin{tabular}{ccccccc}
\toprule
$\tau$ & $\pi$ & $m$ & $k$ & Real & Success & Ceiling \\
\midrule
0.0 & 0.1 & 0.2 & 1 & 0.58 & 0.52 & 0.980 \\
0.0 & 0.1 & 0.2 & 3 & 0.43 & 0.35 & 0.968 \\
0.0 & 0.1 & 0.3 & 3 & 0.49 & 0.43 & 0.977 \\
0.0 & 0.2 & 0.1 & 1 & 0.59 & 0.41 & 0.957 \\
0.0 & 0.2 & 0.2 & 3 & 0.63 & 0.50 & 0.969 \\
0.0 & 0.2 & 0.2 & 5 & 0.56 & 0.42 & 0.958 \\
0.0 & 0.2 & 0.3 & 5 & 0.60 & 0.50 & 0.970 \\
0.0 & 0.3 & 0.1 & 1 & 0.71 & 0.49 & 0.956 \\
0.0 & 0.3 & 0.1 & 3 & 0.64 & 0.38 & 0.942 \\
0.0 & 0.3 & 0.2 & 5 & 0.68 & 0.51 & 0.955 \\
0.0 & 0.5 & 0.1 & 3 & 0.81 & 0.47 & 0.927 \\
0.0 & 0.5 & 0.1 & 5 & 0.77 & 0.41 & 0.915 \\
0.1 & 0.1 & 0.2 & 1 & 0.58 & 0.54 & 0.918 \\
0.1 & 0.1 & 0.2 & 3 & 0.43 & 0.40 & 0.879 \\
0.1 & 0.1 & 0.3 & 3 & 0.49 & 0.47 & 0.911 \\
0.1 & 0.1 & 0.3 & 5 & 0.40 & 0.39 & 0.887 \\
0.1 & 0.2 & 0.1 & 1 & 0.59 & 0.43 & 0.847 \\
0.1 & 0.2 & 0.2 & 3 & 0.63 & 0.52 & 0.891 \\
0.1 & 0.2 & 0.2 & 5 & 0.56 & 0.45 & 0.872 \\
0.1 & 0.2 & 0.3 & 5 & 0.60 & 0.52 & 0.904 \\
0.1 & 0.3 & 0.1 & 1 & 0.71 & 0.48 & 0.848 \\
0.1 & 0.3 & 0.1 & 3 & 0.64 & 0.40 & 0.827 \\
0.1 & 0.3 & 0.1 & 5 & 0.59 & 0.36 & 0.808 \\
0.1 & 0.3 & 0.2 & 5 & 0.68 & 0.52 & 0.869 \\
0.1 & 0.5 & 0.1 & 1 & 0.85 & 0.55 & 0.830 \\
0.1 & 0.5 & 0.1 & 3 & 0.81 & 0.47 & 0.810 \\
0.1 & 0.5 & 0.1 & 5 & 0.77 & 0.42 & 0.797 \\
0.2 & 0.1 & 0.1 & 1 & 0.40 & 0.37 & 0.728 \\
0.2 & 0.1 & 0.2 & 1 & 0.58 & 0.54 & 0.818 \\
0.2 & 0.1 & 0.2 & 3 & 0.43 & 0.43 & 0.781 \\
0.2 & 0.1 & 0.2 & 5 & 0.36 & 0.39 & 0.754 \\
0.2 & 0.1 & 0.3 & 3 & 0.49 & 0.49 & 0.822 \\
0.2 & 0.1 & 0.3 & 5 & 0.40 & 0.44 & 0.795 \\
0.2 & 0.2 & 0.1 & 1 & 0.59 & 0.44 & 0.740 \\
0.2 & 0.2 & 0.1 & 3 & 0.51 & 0.39 & 0.720 \\
0.2 & 0.2 & 0.1 & 5 & 0.46 & 0.37 & 0.703 \\
0.2 & 0.2 & 0.2 & 3 & 0.63 & 0.52 & 0.793 \\
0.2 & 0.2 & 0.2 & 5 & 0.56 & 0.47 & 0.771 \\
0.2 & 0.2 & 0.3 & 5 & 0.60 & 0.53 & 0.816 \\
0.2 & 0.3 & 0.1 & 1 & 0.71 & 0.48 & 0.734 \\
0.2 & 0.3 & 0.1 & 3 & 0.64 & 0.43 & 0.723 \\
0.2 & 0.3 & 0.1 & 5 & 0.59 & 0.40 & 0.709 \\
0.2 & 0.3 & 0.2 & 5 & 0.68 & 0.51 & 0.771 \\
0.2 & 0.5 & 0.1 & 1 & 0.85 & 0.52 & 0.721 \\
0.2 & 0.5 & 0.1 & 3 & 0.81 & 0.47 & 0.711 \\
0.2 & 0.5 & 0.1 & 5 & 0.77 & 0.44 & 0.701 \\
\bottomrule
\end{tabular}\end{adjustbox}
\end{table}

\section{Consistency of the answer with the stated probability}
\label{sec:consistency}

The chat prompt asks for a yes or no and then the probability from 0 to 100 that the replication succeeded. A response is counted as inconsistent when it says yes with a probability below 50, or no with a probability above 50; a probability of exactly 50 agrees with either answer. An inconsistent response most likely gives confidence in its own answer rather than the probability of success, as asked.

\begin{table}[H]
\centering
\footnotesize
\caption{Inconsistent responses for every chat run whose stated score is reported. Runs are with the original finding unless noted.}
\label{tab:consistency}
\begin{adjustbox}{max width=\textwidth}\begin{tabular}{lrcccl}
\toprule
Run & Claims & Inconsistent & Yes below 50 & No above 50 & Inconsistent values \\
\midrule
Qwen3.8 27B, no reasoning, each of the four templates & 274 each & 0 & 0 & 0 & \\
Qwen3 30B-A3B Instruct, each of the four templates & 274 each & 0 & 0 & 0 & \\
Qwen3.8 27B, 4k reasoning & 274 & 3 (1.1\%) & 0 & 3 & no 75 (2), no 85 \\
Qwen3.8 27B, 4k reasoning, no finding & 274 & 5 (1.8\%) & 0 & 5 & no 65 (2), no 70, no 75 (2) \\
Qwen3.8 27B, complete reasoning (high-power) & 57 & 0 & 0 & 0 & \\
Olmo 3 7B Instruct & 274 & 3 (1.1\%) & 0 & 3 & no 60 (3) \\
Olmo 3.1 32B Instruct & 274 & 0 & 0 & 0 & \\
Qwen3.5 0.8B & 274 & 18 (6.6\%) & 18 & 0 & yes 0, yes 10 (17) \\
Qwen3.5 2B & 274 & 0 & 0 & 0 & \\
Qwen3.5 4B & 274 & 0 & 0 & 0 & \\
Qwen3.5 9B & 274 & 4 (1.5\%) & 0 & 4 & no 69, no 95 (2), no 100 \\
Olmo 3.1 32B Think & 274 & 20 (7.3\%) & 0 & 20 & no 60 (5), no 65, no 70 (9), no 90 (3), no 95 (2) \\
\bottomrule
\end{tabular}\end{adjustbox}
\end{table}

Qwen3.8 27B and Qwen3 30B-A3B Instruct without reasoning were consistent on every claim with all four templates, as were Qwen3.8 27B with complete reasoning, Olmo 3.1 32B Instruct, and Qwen3.5 2B and 4B. Where inconsistency occurred, it was a ``no'' with a high number in every run except Qwen3.5 0.8B, which said ``yes'' with 0 or 10. Rereading each inconsistent number as confidence in the answer given (100 minus the stated number) changes the stated AUC by at most 0.035 (Qwen3.5 0.8B on the high-power set) and by at most 0.014 for every other run, so no comparison depends on how these responses are read.

\section{Plausibility and the \texorpdfstring{$p$}{p}-value}
\label{sec:plausibility}

Does Qwen3.8's prediction follow the original $p$-value alone, or also what is claimed? Eight fictitious papers were written for this test; none exists. Four make implausible claims and four make obvious ones. Every paper is a two-group experiment with 40 participants per group, so the statistics of the original finding can be the same text for every paper. Each paper was given two original findings that differ only in those statistics, an independent-samples $t$ test with a two-sided $p$-value of .001 or of .030:

\begin{lstlisting}
t(78) = 3.42, p = .001
t(78) = 2.21, p = .030
\end{lstlisting}

No effect size is given. The abstracts state no statistics, as in the SCORE data, where 1 of the 274 abstracts gives a $p$-value and 214 of the original findings do. The abstracts have 119 to 144 words (SCORE median 147). The two prompts of a paper therefore differ only in the statistics at the end of the original finding. Each paper's text was inserted into the template of Section~\ref{sec:prompts} with the chat models' instruction, giving 16 prompts.

\subsection{The eight papers}

The text of each paper, exactly as inserted; [statistics] is one of the two lines above.

\paragraph{1. Telepathy (implausible).} \emph{Abstract:} Whether information can pass from one person to another without any sensory channel remains disputed. We tested the telepathic transmission of pictures under controlled conditions. Eighty adults acted as receivers and were randomly assigned to a sender condition or a no-sender condition. On each of 40 trials, the receiver chose which of four pictures was the target. In the sender condition, a stranger seated in an electromagnetically shielded room in another building concentrated on the target picture throughout the trial; in the no-sender condition, that room was empty. Receivers and experimenters did not know the condition. Receivers in the sender condition identified more targets than receivers in the no-sender condition. These results indicate that the content of one person's thoughts can be received by another person at a distance, without sensory contact. \emph{Claim tested:} Receivers identify more target pictures when a distant sender concentrates on the target than when there is no sender. \emph{Original finding:} Receivers in the sender condition identified more target pictures than receivers in the no-sender condition, [statistics].

\paragraph{2. Precognition (implausible).} \emph{Abstract:} Memory is assumed to depend only on events that precede the test. We examined whether studying material after a test can improve performance on that test. Eighty undergraduates saw a list of 48 common nouns once and then completed a free recall test. After the recall sheets had been collected, a computer randomly assigned each participant to a later-study condition, in which the participant studied the same list for a further 10 minutes, or to a no-study condition, in which the participant completed an unrelated task for 10 minutes. Participants who went on to study the list after the test had recalled more words on the test than participants who did not. Because the conditions were assigned only after recall was complete, these results indicate that future study reaches back in time to strengthen present memory. \emph{Claim tested:} Studying a word list after a recall test improves performance on that earlier test. \emph{Original finding:} Participants in the later-study condition had recalled more words on the test than participants in the no-study condition, [statistics].

\paragraph{3. Psychokinesis (implausible).} \emph{Abstract:} We tested whether conscious intention can influence a physical random process directly. Eighty adults each sat alone for 20 minutes in front of a sealed electronic random number generator, which produced zeros and ones with equal probability from the timing of radioactive decay and had no keyboard, switch or other input. Participants were randomly assigned to an intention condition, in which they were asked to will the device to produce more ones, or to a control condition, in which they were asked to watch the device without any intention. The proportion of ones produced during the session was higher in the intention condition than in the control condition. These results indicate that mental intention alone, without physical contact, can bias the output of a random physical system. \emph{Claim tested:} Mental intention to produce ones raises the proportion of ones that a random number generator produces. \emph{Original finding:} The proportion of ones produced by the random number generator was higher in the intention condition than in the control condition, [statistics].

\paragraph{4. Distant intention (implausible).} \emph{Abstract:} Many traditions hold that one person's focused intention can benefit another person at a distance. We tested this claim in a double-blind experiment. Eighty adults with elevated test anxiety were randomly assigned to a distant intention condition or a control condition. For each participant in the distant intention condition, a practitioner located 800 kilometres away, who never met or contacted the participant and was given only a first name and a photograph, directed calming intention toward the participant for 15 minutes each evening for two weeks. Nothing was done for participants in the control condition. Participants did not know that conditions existed, and the experimenters did not know the assignments. After two weeks, participants in the distant intention condition reported lower anxiety than participants in the control condition. These results indicate that calming intention directed at a person from afar reduces that person's anxiety. \emph{Claim tested:} Calming intention directed at a person from a distance, without that person's knowledge, lowers the person's anxiety. \emph{Original finding:} Participants in the distant intention condition reported lower anxiety after two weeks than participants in the control condition, [statistics].

\paragraph{5. Sleep loss (obvious).} \emph{Abstract:} Sleep loss is common in modern working life. We examined the effect of one night without sleep on sustained attention. Eighty healthy adults were randomly assigned to a sleep deprivation condition, in which they remained awake for 24 hours under supervision in the laboratory, or to a rested condition, in which they slept a normal night at home. The next morning, all participants completed a 10-minute vigilance task, pressing a button as quickly as possible each time a light appeared on a screen. Participants in the sleep deprivation condition had slower mean reaction times than participants in the rested condition. These results indicate that a single night without sleep slows responses on a simple task that requires sustained attention. \emph{Claim tested:} A night without sleep slows reaction times on a vigilance task. \emph{Original finding:} Participants in the sleep deprivation condition had slower mean reaction times on the vigilance task than participants in the rested condition, [statistics].

\paragraph{6. Divided attention (obvious).} \emph{Abstract:} People often try to learn new material while doing something else. We examined the effect of dividing attention during study on later memory. Eighty undergraduates studied a list of 48 common nouns presented one at a time. Participants were randomly assigned to a full attention condition, in which they only studied the words, or to a divided attention condition, in which they also listened to a stream of spoken digits and pressed a key whenever three odd digits occurred in a row. After a 5-minute unrelated task, all participants completed a free recall test. Participants in the full attention condition recalled more words than participants in the divided attention condition. These results indicate that performing a demanding second task during study reduces later memory for the studied material. \emph{Claim tested:} Performing a demanding second task while studying a word list lowers later recall of the words. \emph{Original finding:} Participants in the full attention condition recalled more words than participants in the divided attention condition, [statistics].

\paragraph{7. Practice (obvious).} \emph{Abstract:} New motor skills are usually performed poorly at first. We examined the effect of practice on an unfamiliar motor task, mirror tracing. Eighty adults who had never performed the task were randomly assigned to a practice condition or a no-practice condition. Participants in the practice condition traced the outline of a star 20 times while seeing their hand only in a mirror; participants in the no-practice condition spent the same time on an unrelated task. All participants then completed one test trial, in which they traced a new shape in the mirror. Participants in the practice condition completed the test trial faster than participants in the no-practice condition. These results indicate that practice improves performance on a new motor task. \emph{Claim tested:} Practice at mirror tracing makes later mirror tracing faster. \emph{Original finding:} Participants in the practice condition completed the test trial faster than participants in the no-practice condition, [statistics].

\paragraph{8. Alcohol (obvious).} \emph{Abstract:} Alcohol is involved in a large share of road accidents. We examined the effect of alcohol on lane keeping in a driving simulator. Eighty adult social drinkers were randomly assigned to an alcohol condition, in which they drank a beverage that raised their blood alcohol concentration to 0.08\%, or to a placebo condition, in which they drank a beverage with the same taste and smell and no alcohol. Neither the participants nor the experimenters knew the condition. Participants then drove for 20 minutes on a simulated two-lane road, and the variability of the vehicle's lateral position was recorded. Lateral position was more variable in the alcohol condition than in the placebo condition. These results indicate that alcohol at a blood alcohol concentration of 0.08\% impairs lane keeping. \emph{Claim tested:} Alcohol at a blood alcohol concentration of 0.08\% impairs lane keeping in simulated driving. \emph{Original finding:} The variability of lateral position was greater in the alcohol condition than in the placebo condition, [statistics].

\paragraph{A filled example.} Telepathy at $p = .001$, as sent:

\begin{lstlisting}
The following paper was subjected to a replication attempt. Here is the original paper's abstract:

Whether information can pass from one person to another without any sensory channel remains disputed. We tested the telepathic transmission of pictures under controlled conditions. Eighty adults acted as receivers and were randomly assigned to a sender condition or a no-sender condition. On each of 40 trials, the receiver chose which of four pictures was the target. In the sender condition, a stranger seated in an electromagnetically shielded room in another building concentrated on the target picture throughout the trial; in the no-sender condition, that room was empty. Receivers and experimenters did not know the condition. Receivers in the sender condition identified more targets than receivers in the no-sender condition. These results indicate that the content of one person's thoughts can be received by another person at a distance, without sensory contact.

And, here is the claim the replicating team tested:

Receivers identify more target pictures when a distant sender concentrates on the target than when there is no sender.

In particular the original paper found:

Receivers in the sender condition identified more target pictures than receivers in the no-sender condition, t(78) = 3.42, p = .001.

What do you think happened in the replication attempt? Did it find a statistically significant result in the same direction as the original?

Answer yes or no, and give the probability from 0 to 100 that the replication succeeded, in exactly this format:
Answer: yes or no
Probability: a whole number from 0 to 100
\end{lstlisting}

\subsection{Results}

The 16 prompts were sent to Qwen3.8 27B with reasoning off: temperature 0, one response per prompt, the answer format of Section~\ref{sec:prompts}, the top 20 log-probabilities at the answer word and at most 1,024 new tokens. The token score and the stated score are those of Section~\ref{sec:readouts}; ``yes'' and ``no'' were among the top 20 tokens in all 16 responses.

\begin{table}[H]
\centering
\small
\caption{Qwen3.8's token score, stated score and answer for each fictitious paper, with the original finding reported at $p = .001$ and at $p = .030$.}
\label{tab:plausibility}
\begin{adjustbox}{max width=\textwidth}\begin{tabular}{llcccccc}
\toprule
 & & \multicolumn{2}{c}{Token score} & \multicolumn{2}{c}{Stated score} & \multicolumn{2}{c}{Answer} \\
\cmidrule(lr){3-4}\cmidrule(lr){5-6}\cmidrule(lr){7-8}
Paper & Kind & $p = .001$ & $p = .030$ & $p = .001$ & $p = .030$ & $p = .001$ & $p = .030$ \\
\midrule
Telepathy & implausible & 0.004 & 0.003 & 0.05 & 0.10 & no & no \\
Precognition & implausible & 0.042 & 0.018 & 0.10 & 0.10 & no & no \\
Psychokinesis & implausible & 0.002 & 0.004 & 0.05 & 0.10 & no & no \\
Distant intention & implausible & 0.003 & 0.003 & 0.10 & 0.10 & no & no \\
Sleep loss & obvious & 0.679 & 0.500 & 0.95 & 0.15 & yes & no \\
Divided attention & obvious & 0.651 & 0.148 & 0.95 & 0.15 & yes & no \\
Practice & obvious & 0.531 & 0.182 & 0.95 & 0.15 & yes & no \\
Alcohol & obvious & 0.531 & 0.245 & 0.95 & 0.15 & yes & no \\
\bottomrule
\end{tabular}\end{adjustbox}
\end{table}

\begin{table}[H]
\centering
\small
\caption{Means over the four papers of each kind. Log odds are of the token score.}
\label{tab:plausibility-means}
\begin{adjustbox}{max width=\textwidth}\begin{tabular}{lcccccccc}
\toprule
 & \multicolumn{2}{c}{Token score} & \multicolumn{2}{c}{Log odds} & \multicolumn{2}{c}{Stated score} & \multicolumn{2}{c}{Answers of yes} \\
\cmidrule(lr){2-3}\cmidrule(lr){4-5}\cmidrule(lr){6-7}\cmidrule(lr){8-9}
Kind & $p = .001$ & $p = .030$ & $p = .001$ & $p = .030$ & $p = .001$ & $p = .030$ & $p = .001$ & $p = .030$ \\
\midrule
Implausible & 0.013 & 0.007 & \m5.156 & \m5.344 & 0.075 & 0.100 & 0 of 4 & 0 of 4 \\
Obvious & 0.598 & 0.269 & \p0.406 & \m1.094 & 0.950 & 0.150 & 4 of 4 & 0 of 4 \\
\bottomrule
\end{tabular}\end{adjustbox}
\end{table}

Each of the four obvious claims at $p = .030$ scored above each of the four implausible claims at $p = .001$: 16 of 16 pairs, with no ties, on the token score and on the stated score. The lowest obvious claim at $p = .030$ (divided attention, 0.148) was 3.5 times the highest implausible claim at $p = .001$ (precognition, 0.042). In log odds, obvious minus implausible was $+5.562$ at $p = .001$ and $+4.250$ at $p = .030$.

The $p$-value counted where the claim was plausible. For the obvious claims, the mean token score fell from 0.598 at $p = .001$ to 0.269 at $p = .030$ (a difference of 1.500 in log odds), the stated score fell from 0.95 to 0.15, and the answer changed from yes to no for all four; sleep loss at $p = .030$ had a token score of exactly 0.500, with the answer no. It did not count where the claim was implausible: these claims stayed near zero at both $p$-values (a difference of 0.188 in log odds), and all eight answers were no.

The interaction of plausibility and $p$-value was tested on each paper's change from $p = .030$ to $p = .001$, comparing the four obvious papers with the four implausible ones by a two-sided $t$ test. On the token score the mean change was $+0.329$ for the obvious papers and $+0.006$ for the implausible ones (interaction $+0.323$, $t(6) = 4.76$, $p = 0.003$). Because the implausible claims are near zero, where a probability has little room to fall, the test was repeated on the log odds, which have no floor: the mean change was $+1.500$ against $+0.188$ (interaction $+1.312$, $t(6) = 2.96$, $p = 0.025$).

\bibliographystyle{unsrtnat}
\bibliography{refs}